\documentclass[aps, pra, twocolumn, nofootinbib, superscriptaddress]{revtex4-1}
\usepackage{amsmath}
\usepackage{amssymb}
\usepackage{graphicx}
\usepackage{latexsym}
\usepackage{amsfonts}
\usepackage{layout}
\usepackage{verbatim}
\usepackage{dcolumn}    
\usepackage{bm}         
\usepackage[T1]{fontenc}
\usepackage{bbold}
\usepackage{mathrsfs}
\usepackage{mathtools}
\usepackage{graphicx}
\usepackage{tikz}
\usepackage{lipsum}
\usepackage{pgf}
\usepackage{xcolor}
\usepackage{hyperref}
\usepackage[table]{xcolor}
\usepackage{tabularx}
\usepackage{tikz}
\usepackage{xcolor}
\usepackage{array}
\usetikzlibrary{positioning}
\usepackage{booktabs}
\usepackage{quantikz}
\usepackage{tikz}
\usepackage{xcolor}
\usepackage{etoolbox}
\usepackage{tabularx}
\usepackage{array}
\usepackage{cancel}
\hypersetup{colorlinks=true,linkcolor={red!50!black},citecolor={blue!50!black},urlcolor={blue!80!black}}
\usepackage[caption=false]{subfig}
\usepackage{braket}

\makeatletter
\newcommand{\cz}{
  \mathord{\mathpalette\vaggelis@z{z}}%
}
\newcommand{\cZ}{
  \mathord{\mathpalette\vaggelis@z{Z}}%
}
\newcommand{\vaggelis@z}[2]{%
  \sbox\z@{$\m@th#1#2$}%
  \ooalign{%
    $\m@th#1#2$\cr
    \hidewidth
    \vrule height \dimexpr.5\ht\z@+0.03ex\relax
           depth -\dimexpr.5\ht\z@-0.03ex\relax
           width .5\wd\z@
    \hidewidth\cr
  }%
  \vphantom{\box\z@}
}
\makeatother
\usepackage{float}
\definecolor{myteal}{RGB}{31, 119, 180}   
\definecolor{myorange}{RGB}{255, 127, 14} 

\usepackage{xcolor}
\definecolor{commentpurple}{HTML}{8E44AD}

\begin{document}

\title{High-rate Quantum LDPC codes on a near-term shuttling spin-qubit processor under correlated noise}


\author{Xinru Tang}\thanks{These authors contributed equally to this work.}\affiliation{Department of Physics, University of Basel, Klingelbergstrasse 82, 4056 Basel, Switzerland}

\author{Omprakash Chandra}\thanks{These authors contributed equally to this work.}\affiliation{School of Mathematical and Physical Sciences, Macquarie University, 2109 NSW, Australia}
\author{Abhikbrata Sarkar}\affiliation{Department of Physics, University of Basel, Klingelbergstrasse 82, 4056 Basel, Switzerland}
\author{Ji Zou} 
\affiliation{Physics Department, King Fahd University of Petroleum and Minerals, 31261, Dhahran, Saudi Arabia}
\affiliation{Quantum Center, KFUPM, Dhahran, Saudi Arabia}
\author{Jelena Klinovaja}\affiliation{Department of Physics, University of Basel, Klingelbergstrasse 82, 4056 Basel, Switzerland}
\author{Gavin K. Brennen}\affiliation{School of Mathematical and Physical Sciences, Macquarie University, 2109 NSW, Australia}
\author{Daniel Loss} \affiliation{Department of Physics, University of Basel, Klingelbergstrasse 82, 4056 Basel, Switzerland}
\affiliation{Physics Department, King Fahd University of Petroleum and Minerals, 31261, Dhahran, Saudi Arabia}
\affiliation{Quantum Center, KFUPM, Dhahran, Saudi Arabia}
\affiliation{RDIA Chair in Quantum Computing}
\date{\today}

\begin{abstract}
High-rate quantum low-density parity-check (qLDPC) codes can reduce the spacetime overhead of large-scale fault-tolerant quantum computing compared with surface codes, but their nonlocal checks are difficult to realize in planar spin-qubit arrays. We develop an optimization protocol to map  stabilizer codes onto \(2\times N\) and \(3\times N\) quantum dot arrays equipped with conveyor mode shuttling. In order to take into account realistic device disorder, we develop a device-specific circuit-level noise model, which captures the coherent and spatiotemporally correlated nature of the noise. On a \(54\)-dot spin qubit device, we map various small qLDPC codes, including color codes, surface codes, a quantum Reed--Muller code, etc. Circuit-level memory simulations of these codes are done under the developed noise model including dynamical decoupling pulse sequences, while SPAM errors are treated as stochastic Pauli errors. We find that  coherent correlated errors produce higher logical failure rates (LFR) than their Pauli-twirled counterparts for \([[7,1,3]], [[12,2,3]]_{\text{BB}} \text{ and } [[12,3,3]]\). We investigate the threshold device parameters for break-even performance of all codes, which suggests that shuttling faster than 2 m/s, CZ gates shorter than 260 ns, pulse errors below $3\times10^{-3}$ are required, while readouts as long as 30 $\mu$s remain tolerable. Finally, we discuss logical Bell state preparation between two logical qubits of $[[12,2,3]]_{\text{BB}}$ code, which fits within the same device architecture, pointing to fault-tolerant logic on near-term spin-qubit devices. 
\end{abstract}

\maketitle
\section{Introduction}

Spin qubits possess great potential to host a practically useful, programmable fault-tolerant quantum computer~\cite{PhysRevA.57.120,Vandersypen2017}. Spins in gate-defined quantum dots were originally envisaged to be controlled via nearby magnetic islands, however, since their introduction, various platforms, encoding, and means of control of spin qubits have been explored~\cite{Hanson2007,Zwanenburg2013,Chatterjee2021,Stano2022,RevModPhys.95.025003}. Notably, electron spin on phosphorus donor atoms in silicon~\cite{Kane1998,Pla2012}, hole spins in planar Ge/GeSi heterostructures~\cite{Hendrickx2020,Hendrickx2021,Scappucci2021} and silicon metal-oxide-semiconductor (SiMOS) devices~\cite{Maurand2016,Liles2024}, single electron spins in planar Si/SiGe~\cite{Yoneda2018,Xue2022,Noiri2022}, SiMOS~\cite{Veldhorst2014,Veldhorst2015} and group III-V semiconductor devices~\cite{Petta2005,Koppens2006} have been extensively studied. The platform has seen remarkable advancements in terms of fidelities of single and two-qubit gates~\cite{Yoneda2018,Lawrie2023,Xue2022,Noiri2022,Mills2022,Madzik2022}, state-preparation and measurement (SPAM)~\cite{Blumoff2022,Takeda2024} and most importantly, scaling of the system while maintaining coherence time of the qubits~\cite{Philips2022,Borsoi2024,John2025,George2025}. One, two, three and four spin confined in neighbouring quantum dots are catagorised as Loss-Divincenzo (LD) qubits~\cite{PhysRevA.57.120}, singlet-triplet (ST) qubits~\cite{Levy2002,Petta2005}, exchange-only (EO) qubits~\cite{DiVincenzo2000,Laird2010,Weinstein2023} and singlet-only exchange-only qubits~\cite{Sala2017,Foulk2025}, respectively. The collective effort of this field of study in recent times has pushed towards scalability~\cite{GonzalezZalba2021,Zwerver2022}, which naturally puts gate-defined quantum dots in Si and Ge in the focus of noisy intermediate scale quantum (NISQ) era~\cite{Preskill2018} in the context of spin qubits.

However, high error rates of qubits in current quantum devices including those in semiconductor systems, pose a major obstacle to building a fault-tolerant quantum computer at scale. Quantum error correction (QEC) provides a way to suppress these errors by encoding logical information into redundant degrees of freedom. The surface code is arguably the most popular encoding scheme~\cite{Bravyi1998, fowler2012surface,google2023suppressing}, since it requires only nearest-neighbor interactions for QEC and logical computation~\cite{fowler2012surface, horsman2012surface}. However, surface-code-based quantum computing architectures can incur substantial space and time overheads~\cite{fowler2012surface,gidney2019, gidney2025factor}, requiring \(10^6\) physical qubits for applications such as factoring with Shor's algorithm~\cite{gidney2025factor} and estimating the energy of a 100-site Fermi--Hubbard model~\cite{babbush2018encoding}. High-rate quantum low-density parity-check (qLDPC) codes~\cite{tillich2014quantum,panteleev2022asymptotically,leverrier2022quantum,bravyi2024high} allow more logical qubits to be encoded within a given physical-qubit budget than surface-code architectures, reducing the spacetime overhead by several orders of magnitude~\cite{webster2026pinnacle, cain2026shors}. However, a major bottleneck in implementing high-rate qLDPC codes in hardware is their geometrically non-local stabilizers, so measuring them requires establishing entanglement across distant qubits~\cite{Breuckmann2021, Xu2024,Berthusen2025local}.

Spin shuttling offers a way to connect distant qubits in planar spin-qubit arrays~\cite{Taylor2005,Fujita2017,Yoneda2021,Noiri2022shuttling,Zwerver2023,vanRiggelen-Doelman2024,Boter2022,Kunne2024}. Device designs and experiments in silicon have explored how to transport electrons between separated sites while preserving spin coherence~\cite{Seidler2022,Langrock2023,Struck2024,Xue2024,DeSmet2025}. Recent theory proposals have used spin shuttling to measure the non-local stabilizers of qLDPC codes in silicon spin-qubit architectures~\cite{chadwick2026cablecar,chow2026syndrome}. Here we focus on a model small spin qubit device with 54 quantum dots, arranged either in bilinear ($2{\times}N$)~\cite{Siegel2024} or trilinear ($3{\times}N$)~\cite{li2026tri} quantum dot arrays, and map suitable qLDPC codes onto the architecture. We establish that with data qubits on a static `rail' and check ancilla on adjacent shuttling rail(s) where all qubits on that rail move uniformly via conveyor-mode shuttling, valid hook-free~\cite{Dennis2002} syndrome extraction circuit schedule of qLDPC codes can be found. Once a valid ordering is established at a certified code circuit distance, we carry out multi-layer optimization on the scheduling. First we minimize the number of additional empty dots the ancillas require on the shuttling rail(s), then optimize the ancilla lifetime, and then minimize the QEC cycle time. Furthermore, we also take readout port availability on device into account, and compute our QEC schedule for hardware with minimal number of readout dot available, as well as with abundance of readout ports.

To benchmark the performance of the codes run on the 54-dot processor, we look to build a device-specific noise model. Past efforts in building circuit-level noise models in spin qubits have been rather simplified~\cite{HetenyiWootton2024,gutierrez2025comparison,chadwick2025manufacturable}. Typically, an error channel is assigned to every location of the circuit, where single-, two-qubit, idling, SPAM errors are drawn independently, often based on depolarizing noise model~\cite{fowler2012surface, yang2026hardware}. However, in labs, the errors suffered by qubits is far different than what is usually considered in simulations \cite{Google2025, bluvstein2024logical}. On a single spin qubit regime, spatially and temporally correlated noise from charge noise due to two level fluctuators (TLFs) in the qubit environment is well understood~\cite{RevModPhys.86.361,PhysRevB.100.165305,PhysRevB.110.235305,Boter2020,Yoneda2022,AriasPRA2023,zou2024spatially,5mr9-84qh}. Consequentially, experiments have benefited from noise analysis to carefully design dynamical decoupling sequences and have achieved high single- and two-qubit gate fidelities~\cite{Yoneda2018,Connors2022}. For shuttling-based spin-qubit based QEC, transport introduces extra errors which has been studied in various numerical studies~\cite{Siegel2024,Yenilen2025,Moncy2026,IncertiMedici2026,Escofet2026shuttlingbus,siegel2026nest,cai2026utilityscalequantumcomputingusing}. However, most noise model considered so far remain independent Pauli channels \cite{Siegel2024, chadwick2026cablecar,yang2026hardware}. Recently,  Gravier \textit{et al.}~\cite{Gravier2025} have investigated distance-3 surface code implementation in silicon under $1/f$ noise, retaining the temporal correlations of each qubit's noise across gates and rounds; spatial correlations, however, are considered only in the limits of independent and globally shared noise, and shuttling is treated as rescaled idling. Therefore, a more detailed noise model is required to capture the underlying physics of the device. This work addresses this need by developing a model of coherent, spatiotemporally correlated errors that accounts for how qubit shuttling trajectories determine correlations between errors at different locations and times.

We quantify how coherent correlated noise affects performance of the mapped qLDPC codes, employing Frontier \cite{Leverrier2026Frontier} and  BP-OSD~\cite{Panteleev2021degeneratequantum,Roffe2020}  decoders to the noisy circuit. Using the Pauli-twirled model~\cite{GellerZhou2013,Gutierrez2016Coherent, Bravyi2016}, we study the logical failure rate (LFR) statistics across codes and schedules. We compare the full coherent correlated noise against the Pauli-twirled noise for $[[7,1,3]]$ Steane~\cite{steane1996multiple}, $[[12,2,3]]$ BB and $[[12,3,3]]$ check-deletion codes, along with studying the full noise LFR with varying correlation length $\xi$ and correlation time $\tau_c$. We also examine the dependence of the LFR on several device parameters in the Pauli-twirled noise model. Finally, we implement principal component regression (PCR)~\cite{Massy1965,Jolliffe2002} to identify a collection of code parameters that ranks them, and discuss how logical operation can be implemented on the device.

\section{Mapping qLDPC codes onto the 54 dot architecture} \label{sec:mapping}
\begin{figure*}[t]
    \centering
    \includegraphics[width=\linewidth]{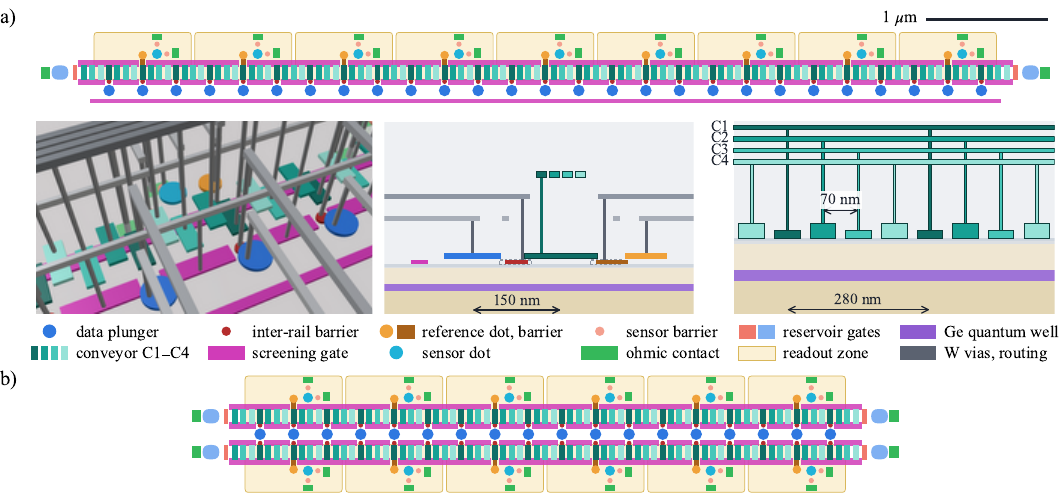}
    \caption{{\bf Design of a 54 dot processor hosting spin qubits.}
    (a) ({\it top panel}) Bilinear ($2{\times}N$) arrangement of the quantum dots, with a static data rail and a shuttling ancilla rail. Each readout port (shaded) consists of a `reference' dot facing the ancilla rail, and a charge sensor beside it. Each sensor can readout three qubits at 0, -1, and +1 relative positions to it. ({\it bottom panel}) Close-up of the three dimensional arrangement of the gates ({\it left}), with the side view signifying the vias coming out of the gate-planes ({\it center}). The four clavier gates (C1-C4) enable conveyor-mode shuttling of ancilla qubits ({\it right}). (b) The check-data-check (C-D-C) trilinear ($3{\times}N$) layout, with the static data rail in the middle and the shuttling ancilla rails on either side. Note that, for $3{\times}N$ we also consider the data-check-data (D-C-D) arrangement.}
    \label{fig1:spinQCdesign}
\end{figure*}

{\it Device geometry and operation.} We study a near-future spin qubit quantum processor which hosts up to 54 quantum dots, arranged in a bilinear or a trilinear fashion (Fig.~\ref{fig1:spinQCdesign}). To implement the parity checks of qLDPC codes, the rails hosting ancilla (check) qubits are equipped with conveyor mode shuttling~\cite{Langrock2023,Kunne2024}, while the data qubits sit in static dots. For the implementation in Fig.~\ref{fig1:spinQCdesign}, we take hole spins in planar Ge/SiGe, owing to its no-valley and no-micromagnet advantage~\cite{Scappucci2021,Fang2023}. Conveyor-mode shuttling has so far been demonstrated for electrons in Si/SiGe~\cite{Seidler2022,Struck2024,Xue2024,DeSmet2025}; here we assume that comparable performance carries over to holes. Each conveyor is a channel of clavier gates with pitch $p_c {\approx}70$~nm, interleaved on two gate layers  and wired as four phases (Fig.~\ref{fig1:spinQCdesign}a), so a rail of any length needs only four lines~\cite{Seidler2022,Struck2024}. The resulting traveling potential has wavelength $\lambda {=} 4p_c {=} 280$~nm, which matches the data rail pitch $\ell = \lambda$, so that each moving minimum faces exactly one data dot. The separation between the rails is $\ell_r{=}150$~nm and the data plungers have a diameter of $\approx 95$~nm. The movement of all ancillas together by $\delta$ sites corresponds to advancing the phase of the clavier gates by $2\pi\delta$. Ancillas are loaded from reservoirs at the ends of the conveyor, and the data qubits are transferred onto the static rail through the barrier gates.

Single-qubit rotations on an ancilla can be implemented via the shared conveyor drive, using electrically driven spin resonance (EDSR)~\cite{Golovach2006,Bulaev2007,Nowack2007,PhysRevLett.97.240501}. The phases on the conveyor gate voltages determine the ancilla locations, where the qubit frequencies are determined by the local electrostatic environment~\cite{Venitucci2018,Crippa2018,Hendrickx2024sweet}. A microwave tone applied to a conveyor gate phase then rotates only the resonant ancilla. The barrier gates between each data site and the conveyor switches the exchange interaction, which produces a CZ gate~\cite{Meunier2011efficient,Watson2018A,Hendrickx2020}. The data qubits also need individual rotations which is essentially EDSR on their own plungers. For electron spins in Si/SiGe the same architecture applies with the synthetic spin-orbit field provided by a micromagnet~\cite{Tokura2006,PioroLadriere2008}, or the local electrostatics, or strain~\cite{SarkarLoss2026}. Similar to holes, the Larmor frequency is then position dependent along the conveyor, so an ancilla is brought into resonance with a shared drive by choosing its parking position through the clavier phase. However, electron shuttling fidelity in conveyor is constrained via the valley splitting~\cite{Langrock2023,Losert2024,Volmer2024,Volmer2026}. 

An ancilla is readout is done via spin-to-charge conversion with a nearby sensor dot. 
Typical tools would be latched PSB with the reference dot or RF reflectometry~\cite{Hendrickx2020,Hendrickx2021,Kelly2025readout}. We take $t_{\rm meas}{=}2\,\mu$s and an error $p_{\rm meas}$ (Table~\ref{tab:noise}). Reported single-shot fidelity of Ge hole readout is $\sim$97\%~\cite{Kelly2025readout}, which lies within our readout-error sweep (Fig.~\ref{fig:trends}f). With regards to QEC experiment, the measurement is mid-circuit, since the data qubits and the other ancillas idle under dynamical decoupling while readout takes place~\cite{jones2025mid}. Since the measurement is projective, the ancilla is simply returned afterwards to its initial state by a $\pi$ pulse conditioned on the recorded outcome. Hence we model this reset as a 25\,ns operation with error $p_{\rm prep}$. Data qubits are measured only at the end of a memory experiment. After the last round the ancillas are reset, aligned with the data qubits and used as the partners of a vertical Pauli-spin-blockade readout through the barrier that also mediates the CZ gates~\cite{dijkema2026simultaneous}. For an $X$-basis readout each data qubit first receives a Hadamard, and the outcome is then transferred to the reference dot by a second charge transition~\cite{van2021electron} and read by the sensor.

{\it Scheduling and mapping optimization for small qLDPC codes.} The non-trivial, non-local connectivity required for qLDPC codes can be mapped onto conveyor-belt shuttling sequences, which effectively enables all-to-all connectivity between the physical qubits~\cite{Siegel2024,Micciche2026,chadwick2026cablecar,IncertiMedici2026,Nguyen2026disassembling}. Considering the scarcity of quantum dots in near-term devices, we focus only on CSS codes~\cite{calderbank1996good,steane1996multiple} fit to run on the proposed spin qubit processor in Fig.~\ref{fig1:spinQCdesign}. These codes~\cite{unitary2026qldpc} require no more than $54$ quantum dots in total including data, check, and empty quantum dots needed to support shuttling (Tab.~\ref{tab:small_qldpc}). Note that this selection is not an exhaustive search and our method allows the required quantum-dot budget to be readily estimated for other codes. Initially, we construct valid low-depth syndrome-extraction schedules with a constraint-based solver~\cite{zhang2026optimal}. In such a schedule, each CNOT is assigned to one time step, and the CNOTs within a time step act on disjoint pairs of qubits~\cite{Tremblay2022,zhang2026optimal}. We retain several schedules which tie for the highest confirmed native circuit distance~\cite{ManesClaes2025,bravyi2024high}, computed for circuit-level depolarising noise with gate, preparation, measurement and idle faults in \texttt{Stim}~\cite{gidney2021stim}. We assume that only the sensors next to the occupied dots and the empty dots required for shuttling, are available for readout.
\begin{figure}[htbp!]
\centering
\includegraphics[width=\linewidth]{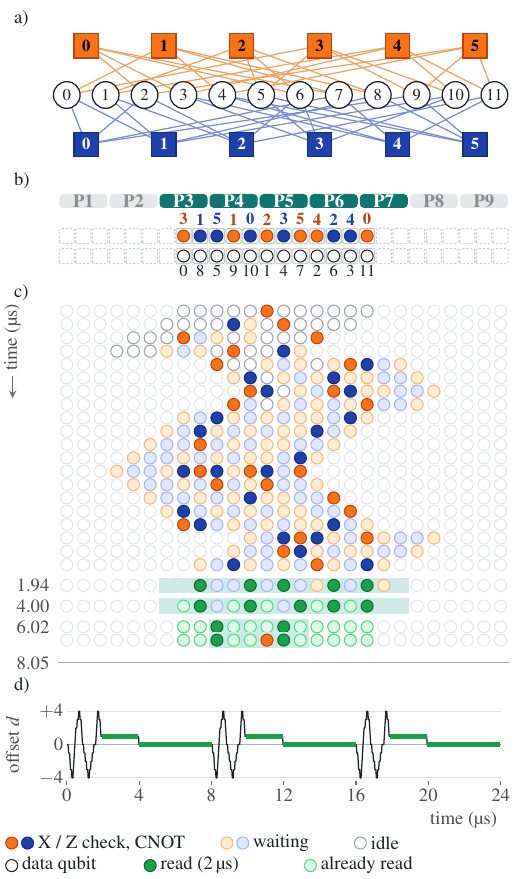}
\caption{{\bf Shuttling schedule of the $[[12,2,3]]$ BB code on the $2{\times}N$ device.} (a) Tanner graph of the \([[12,2,3]]\) \cite{andersen2025small} code with the $X$ checks (orange), the data qubits (white) and the $Z$ checks (blue). (b) Optimized layout of the checks on the conveyor (top) and of the data qubits on the static rail (bottom). The readout sensors are marked P1-P9. (c) Time slices of the movement of conveyor during a syndrome extraction round: an X (Z) ancilla is labeled white while idling before its first CNOT, dark red (dark blue) when it is involved in a CNOT, light red (light blue) while it waits for its next CNOT, dark green during its readout and light green once read. The readout stops are labeled with their start time in $\mu$s. A full QEC cycle consisting of three rounds of syndrome extraction takes around 
$24.0\,\mu$s. (d) Offset of the conveyor which denotes maximum shift from the initial layout given in (b) against time, with the readouts in green, largest offset $\pm 4$. }
\label{fig:schedule}
\end{figure}

Using fewer dots lets a code fit on smaller devices, and shorter operation times reduce the dephasing that the data and check qubits accumulate in each round. To map the code schedules onto the device, we therefore first fix the rail width, i.e. the fewest dots per rail that let every CNOT happen. The CP-SAT~\cite{CPSAT} algorithm finds this rail width for all chosen schedules with a proven lower bound (App.~\ref{app:scheduler}). At this width we then minimize, in order, the longest ancilla lifetime $L$, the total lifetime, the cycle time $T_{\mathrm{cyc}}$ and the waits for readout. Each later quantity breaks ties between candidates that are equal in the earlier ones. To emphasize, $L$ is the time a check qubit carries syndrome information, from the start of its first CNOT to the start of its readout, including the idle, shuttling and waiting intervals in between. $T_{\mathrm{cyc}}$ includes preparation, CNOTs, shuttling and sensor waiting of all ancillas. It also includes the return time of ancillas after the final readout, and their reset time. The largest rail offset $R$ only breaks the remaining ties. The above delineated scheduler follows each certified CNOT order exactly, so every schedule keeps the order's circuit distance (App.~\ref{app:scheduler}).

\begin{table}[t]
\centering
\footnotesize
\setlength{\tabcolsep}{3pt}
\renewcommand{\arraystretch}{1.08}
\begin{ruledtabular}
\begin{tabular}{@{}lccccc@{}}
Code & $w$ & $d_{\rm circ}$ & $2{\times}N$ & \multicolumn{2}{c}{$3{\times}N$ $N_D(T_{\text{cyc}}$, $\mu$s)} \\
 &  &  & $N_D(T_{\text{cyc}}$,$\mu$s) & C--D--C & D--C--D \\
\midrule
$[[7,1,3]]$ & 4 & 3 & 19 (5.24) & 21 (5.19) & 18 (5.54) \\
$[[9,1,3]]_{\rm RS}$ & 2,\,4 & 3 & 22 (7.26) & 27 (5.51) & 21 (4.79) \\
$[[10,2,3]]_{\rm 2BGA} $ & 6 & 3 & 32 (10.72) & 42 (6.82) & -- \\
$[[12,2,3]]_{\rm BB}$ & 4 & 3 & 32 (8.00) & 40 (6.16) & -- \\
$[[12,2,3]]$ & 4 & 3 & 29 (8.26) & 36 (5.77) & 28 (6.61) \\
$[[12,3,3]]$ & 4,\,6 & 3 & 31 (9.86) & 40 (7.01) & 28 (7.66) \\
$[[14,2,3]]$ & 4 & 3 & 33 (8.45) & 42 (6.16) & -- \\
$[[16,6,3]]$ & 5,\,6 & 3 & 37 (9.44) & 48 (7.13) & 34 (7.39) \\
$[[18,4,3]]$ & 4,\,5 & 3 & 43 (9.98) & -- & -- \\
\midrule
$[[12,2,4]]$ & 4,\,6 & 3 & 32 (9.87) & 42 (6.60) & 30 (7.45) \\
$[[16,1,4]]_{\rm RS}$ & 2,\,4 & 4 & 36 (7.82) & 48 (8.20) & -- \\
$[[16,2,4]]_{\rm RT} $ & 4 & 4 & 42 (8.55) & 52 (8.57) & -- \\
$[[16,4,4]]$ & 6 & 3 & 40 (11.19) & 52 (8.00) & -- \\
$[[16,6,4]]_{\rm RM}$ & 8 & 3 & 38 (11.36) & 48 (8.08) & 34 (7.84) \\
$[[18,4,4]]_{\rm BB}$ & 6 & 3 & 52$^\dagger$ (12.47) & -- & -- \\
\midrule
$[[17,1,5]]_{\rm A}$ & 4,\,8 & 4 & 42 (9.65) & 51 (8.92) & -- \\
$[[17,1,5]]_{\rm B}$ & 4,\,8 & 4 & 42 (9.91) & 51 (9.20) & -- \\
$[[19,1,5]]$ & 4,\,6 & 4 & 47$^\dagger$ (10.19) & -- & -- \\
\end{tabular}
\end{ruledtabular}
\caption{Resource estimation in terms of total dot count $N_{\rm D}$ and QEC cycle time $T_{\rm cyc}$ of the selected CSS codes after our mapping optimization routine on the $2{\times}N$ and the two $3{\times}N$ device. $N_{\rm D}$ counts the $n$ data qubits, and all dots of the one conveyor rail for $2{\times}N$ and data-check-data (D-C-D), and two for check-data-check (C-D-C). $w$ denotes the check weight and $d_{\rm circ}$ is the best circuit distance found for the schedule after a heuristic search. For codes requiring $>54$ QDs, $N_D,\,T_{\rm cyc}$ are not provided. Note that, the $\dagger$ entries need a shuttling rail of $>27$ dots, albeit they still fit the 54-dot upper limit. Subscripts {\bf RS}: rotated surface code, {\bf 2BGA}: two-block group-algebra code \cite{LinPryadko2023}, {\bf BB}: Bivariate-bicycle code \cite{bravyi2024high}, {\bf RT}: rotated toric code, {\bf RM}: quantum Reed-Muller code \cite{steane1996multiple}. \([[17,1,5]]_{\rm A}\): two-dimensional color code, \([[17,1,5]]_{\rm B}\): (4.8.8) color code, and \([[19,1,5]]\): triangular (6.6.6) color code \cite{BombinMartinDelgado2006} (see App.~\ref{app:code_constructions}). Note that the two $[[12,2,3]]$ entries have different construction, one is BB (12 checks) whereas the other has 10 checks~\cite{unitary2026qldpc}.} \label{tab:small_qldpc}
\end{table}
The conveyor reads the checks either as soon as their CNOTs are done ({\it interleaved} readout) or after all CNOTs of the round ({\it end} readout). With the decoupled idle windows of Sec.~\ref{sec:results}, end readout gives the lower ($0.93\times$) logical failure rate, as well as the shorter cycle for every code but $[[10,2,3]]$ on $2{\times N}$. This work hereon therefore uses {\it end} readout. App.~\ref{app:statistics} compares the two schemes and lists the cycle times of interleaved readout (Table~\ref{tab:interleaved}). Tab.~\ref{tab:small_qldpc} lists the qLDPC codes on the $2{\times}N$ architecture with dot count $N_{\rm D}{\leq}54$. Here, $N_{\rm D}$ counts the $n$ data qubits and every dot of the conveyor rail. The cycle time $T_{\rm cyc}$ covers the CNOT layers, the shuttling of the ancillas to the sensors, readout, return and a collective reset; for rounds run continuously (App.~\ref{app:scheduler}) it is the time of the $d$ rounds divided by $d$. The circuit distances $d_{\rm circ}$ are the best found in a finite search over native schedules under circuit-level depolarizing noise.
\section{Correlated noise model}
\label{sec:noise}

It has been established that noise in quantum dot arrays is correlated over several dot pitches, and over times much longer than a single gate~\cite{Yoneda2022,AriasPRA2023,RojasArias2025InferringCN,RojasArias2024TheOO,Donnelly2025,Boter2020}. Errors are therefore correlated on different qubits, and on the same qubit at different times~\cite{rajmohan2026correlated}. We model errors in the syndrome extraction circuit as coherent rotations generated by one shared fluctuating field. Each qubit integrates this field along its trajectory over the time window that the schedule assigns to it. From a few device parameters (dephasing time, dot radius, noise correlation length and correlation time, spin-orbit length, operation times, shuttle velocity, Larmor frequency, and relative exchange noise) and the schedule (qubit spacetime trajectories), the model returns the covariance matrix $\Sigma$ of all error angles [Eq.~\eqref{eq:sigma}]. The diagonal of $\Sigma$ gives the size of each error and the off-diagonal elements give the correlations between errors. The correlations and coherence are thus derived from the device layout and the schedule, which to our knowledge has been done for the first time. State-preparation and measurement (SPAM) errors and pulse control errors are not generated by the noise field and are added as independent stochastic Pauli errors. Since Ge hole spins have no nearby valley states, leakage errors are not included.

{\it The noise field.} We label each qubit $q$ by the position $\mathbf r_q(t)=(x_q(t),y_q)$ of the center of its dot, which moves along the rail ($x$ axis) for a shuttled qubit and is fixed otherwise. We assume the hole or electron moves slowly enough that it follows its dot adiabatically~\cite{Langrock2023,PRXQuantum.5.020353}, so its position equals the dot coordinate $x_q(t)$ up to its orbital spread within the dot (App.~\ref{app:noise}). The qubits evolve under
\begin{equation}
H(t)=H_0(t)+\frac12\sum_q \mathbf h\big(\mathbf r_q(t),t\big)\cdot\boldsymbol\sigma_q ,
\label{eq:H}
\end{equation}
where $\boldsymbol\sigma_q$ is the vector of Pauli matrices of qubit $q$ and $H_0(t)$ is the ideal Hamiltonian of the schedule, containing the Zeeman terms, single-qubit drives and two-qubit exchange couplings. The shared noise field $\mathbf h$ is a Zeeman-like term, emanated from charge noise, mediated by $g$-tensor modulation for holes~\cite{BoscoHetenyiLoss2021,Hendrickx2024sweet} or micromagnet field gradient for electrons~\cite{Yoneda2018,Struck2020Low}, together with the residual hyperfine field~\cite{Fischer2008,BoscoLoss2021}. We take $\mathbf h$ to be a zero-mean Gaussian random field over the plane of the array and over time (a Gaussian random sheet), fully specified by its two-point correlation function. Particularly, we use the Ornstein-Uhlenbeck (OU) sheet~\cite{mokeev2024modelingdecoherencefidelityenhancement,zhang2025,zhang2026trajectorydependentdecoherenceleakageshuttling,Uhlenbeck1930},
\begin{equation}
\big\langle h_a(\mathbf r,t)\,h_b(\mathbf r',t')\big\rangle
=\Lambda_{ab}\,\sigma^2\,e^{-|\mathbf r-\mathbf r'|/\xi}\,e^{-|t-t'|/\tau_c},
\label{eq:kernel}
\end{equation}
which is exponentially correlated over a length $\xi$ and a time $\tau_c$. Its three components are independent and of equal strength, i.e. $\Lambda_{ab}=\delta_{ab}$. The standard deviation $\sigma$ is fixed such that a stationary {\it parked} qubit reproduces the measured dephasing time (App.~\ref{app:noise}). Charge noise, the main contributor to $\mathbf h$, originates from two-level fluctuators (TLFs)~\cite{RevModPhys.95.025003,PhysRevB.110.235305,PhysRevB.100.165305,PhysRevB.108.045305}, each of which produces random telegraph noise (RTN) with a Lorentzian spectrum~\cite{10.1063/1.1721637,Kirton01011989}. TLFs with switching rates distributed uniformly on a logarithmic scale add up to the commonly inferred $1/f$ spectrum~\cite{RevModPhys.53.497,RevModPhys.86.361,Struck2020Low}. For many weakly coupled TLFs the sum is Gaussian by the central-limit theorem, and the $1/f$ noise is a superposition of OU fields with different $\tau_c$, so it can be built from the same model by summing OU fields~\cite{Bergli2009,RevModPhys.86.361}; here we use a single $\tau_c$. 
Noise dominated by a few strongly coupled TLFs remains non-Gaussian~\cite{PhysRevResearch.6.033175,Galperin2006}, and we postpone that study till a future publication.

{\it Qubit evolution in the SOI frame.} The spin-orbit interaction (SOI) rotates the spin of a shuttling qubit~\cite{PhysRevLett.97.240501,vanRiggelen-Doelman2024}. This rotation can be removed locally by a gauge transformation~\cite{PhysRevB.67.115324, PRXQuantum.5.020353}, namely a rotation of the spin about the SOI axis $\hat{\mathbf n}_s$ by an angle proportional to the position of the hole. In this SOI frame the orbital motion no longer depends on the spin and the Zeeman and noise terms of qubit $q$ become
\begin{small}
\begin{equation}
\tilde{H}_q(t)\!{=}\!\tfrac {D(x_q)}2\!\big[\boldsymbol\omega_B{+}\mathbf h(\mathbf r_q,t)\big]\!\cdot\boldsymbol\sigma,
D(x)\!{=}\!R_{\hat{\mathbf n}_s}\!(q_0x)\big(P_\parallel{+}\mathcal D P_\perp\big).
\label{eq:dressed}
\end{equation}\end{small}Here $\boldsymbol\omega_B$ is the Zeeman vector, $R_{\hat{\mathbf n}_s}(\varphi)$
is the rotation by $\varphi$ about $\hat{\mathbf n}_s$, with $q_0{=}2/\ell_{\rm so}$ per unit length and $\ell_{\rm so}$ the spin-orbit length. $P_\parallel$ and $P_\perp$ are the projectors onto $\hat{\mathbf n}_s$ and onto the plane perpendicular to it. The Debye-Waller factor is $\mathcal D{=}e^{-a^2/\ell_{\rm so}^2}$~\cite{PhysRevResearch.3.013081,PRXQuantum.5.020353}, given here for a Gaussian orbital of radius $a$. $\mathcal{D}$ results from the spread of the rotation angle over the orbital and reduces the components perpendicular to $\hat{\mathbf n}_s$ (App.~\ref{app:noise}). The applied field and the noise field are thus transformed by the same matrix $D$. As the dot moves, the local quantization axis $\boldsymbol\Omega(x_q){=}D(x_q)\,\boldsymbol\omega_B$ winds about $\hat{\mathbf n}_s$ by $2\ell/\ell_{\rm so}$ per hop of pitch $\ell$ at constant magnitude, and the noise field winds with it. Hereon we work in this SOI frame, where operator $\mathcal{O}$ is now denoted by $\tilde{\mathcal{O}}$.

Without noise, qubit $q$ evolves under $\tilde{H}_0(t)$, with the propagator $\tilde{U}_0(t_1,t_0){=}\mathcal T\exp\big[\!-i\int_{t_0}^{t_1}\tilde{H}_0(t')\,dt'\big]$. 
Between gates the spin evolution is essentially a precession about the local and temporal quantization axis $\boldsymbol\Omega(x_q(t))$. During a gate $\tilde{H}_{0}(t)$ also contains the drive or the exchange coupling. For a parked qubit the spin quantization axis is constant, while for a qubit shuttled at velocity $v$ the axis winds about $\hat{\mathbf n}_s$ at the rate $q_0v$. We remove this winding with the unitary transformation $W(t){=}\exp[i(\theta_0+q_0vt)\,\hat{\mathbf n}_s{\cdot}\boldsymbol\sigma/2]$, where $\theta_0$ is the winding angle at the starting position. Including $\theta_0$ ties the frame to absolute position and keeps it consistent across the circuit. In this {\it co-winding frame}, the noiseless Hamiltonian is $\tilde{H}_{w}{=}W\tilde{H}_0W^\dagger+i\dot{W}W^\dagger$ (App.~\ref{app:noise}). The propagator in the co-winding frame is $\tilde{U}_w(t){=}\exp[-i\tilde{H}_{w}t]\tilde{U}_w(0)$, with $\tilde{U}_w(0){=}W(0)$ since $\tilde{U}_0(0){=}1$. Transforming back, the propagator in the SOI frame is  
$\tilde U_0(t)=W^\dagger(t)\,e^{-i\tilde H_wt}\,W(0)
=e^{-i(\theta_0+q_0vt)\,\hat{\mathbf n}_s\cdot\boldsymbol\sigma/2}\,e^{-i\tilde H_wt}\,e^{i\theta_0\,\hat{\mathbf n}_s\cdot\boldsymbol\sigma/2}$. Gates are calibrated with respect to the local axis of the dot in which they act, so the winding by itself causes no error. 

{\it Noisy single-qubit pulses.} Single-qubit gates are resonant pulses. The Hadamard gate is a $\pi/2$ rotation about $y$ of duration $t_{\pi/2}$ in the rotating frame, up to a virtual $Z$ rotation, so during the pulse $\tilde H_0$ also contains the drive (App.~\ref{app:noise}). Pulse imperfections that do not come from the field, such as amplitude and detuning errors, are added as a depolarizing error after every Hadamard, including those inside CNOTs. Its probability $p_{\rm 1Q}$ is set by the best reported single-qubit gate fidelities~\cite{Hendrickx2024sweet,Wang2024hopping,Yu2026magnet}. Parked idle windows are protected by Carr--Purcell--Meiboom--Gill (CPMG) dynamical decoupling~\cite{PhysRev.94.630,Meiboom1958}. A window of length $w$ receives $n\le w/t_\pi$ pulses at times $(k{-}1/2)\,w/n$. We choose $n$ to minimise the total error and keep the number of pulses even in each idle stretch between two gates. We approximate the dynamical decoupling pulses as {\it instantaneous} for the field. The field acts through the whole idling window and changes sign at each pulse. This approximation ignores coherent transverse error of a finite decoupling pulse, but our pulse sequence optimization enforces an even pulse count per idling window, so these coherent rotations add up with opposite sign, producing minimal effects compared to the pulse control error $p_\pi$(App.~\ref{app:dd}).

{\it Noisy two-qubit gates.} We implement the CNOT gate as $(I\otimes H)\,\mathrm{CZ}\,(I\otimes H)$~\cite{Nielsen_Chuang_2010,Watson2018A}: first a Hadamard pulse on the target while the control idles, then a CZ on both qubits, and finally a second Hadamard pulse with control qubit idling. The CZ gate is performed in the large-detuning regime $|\Delta\omega|{\gg} J$, where the exchange coupling reduces to the Ising coupling $JZ_1Z_2/4$ in the local frames of the two qubits~\cite{PhysRevResearch.2.033036,Geyer2024Anisotropic}. This term gives a CZ gate, up to virtual Z rotations, after $t_{\rm CZ}{=}\pi/J$~\cite{Meunier2011efficient,PhysRevB.97.085421}. 
The fluctuation in the exchange originates from the fluctuation in the qubits' separation~\cite{PhysRevB.59.2070,PhysRevLett.96.100501,PhysRevResearch.2.033036}, and therefore, is proportional to the difference in noise on control and target qubits: $\delta J(t){=}\chi\,\hat{\mathbf c}\cdot\!\big[\mathbf h(\mathbf r_c,t){-}\mathbf h(\mathbf r_t,t)\big]$. Here, $\hat{\mathbf c}$ is the direction of the displacing component and $\chi$ an exchange susceptibility. We set $\chi$ such that the relative exchange noise $\rho{=}\sqrt{\langle\delta J^2\rangle}/J{=}1\%$, a typical experimental value~\cite{Walelign2024,Hamonic2025}. The resulting error is the rotation $e^{-i\theta_J Z_1Z_2/2}$ with $\theta_J{=}\tfrac12\int_{\rm CZ}\delta J(t)\,dt$.

{\it Error angles.} In the weak field limit, i.e.\ when $\sigma\tau{\ll}1$ over an operation of duration $\tau$, we treat the noise field to first order in the interaction picture with respect to the noiseless evolution (first-order Magnus expansion)~\cite{Magnus1954,Blanes2009,TangGate2026}. The noisy evolution of qubit $q$ during an operation from $t_0$ to $t_1$ is then the ideal operation $\tilde{U}_0(t_1,t_0)$ preceded by the error rotation $U{=}e^{-i\boldsymbol\theta\cdot\boldsymbol\sigma/2}$, with
\begin{equation}
\boldsymbol\theta{=}\!\int_{t_0}^{t_1}\!dt\,\tilde{U}_0(t,t_0)^{\dagger}\,\mathbf D\big(x_q(t)\big)h\big(\mathbf r_q(t),t\big)\tilde{U}_0(t,t_0).
\label{eq:angle}
\end{equation}
Here $D(x_q)$ dresses the noise field as in Eq.~\eqref{eq:dressed}, and $\tilde{U}_0(t,t_0)$ expresses it in the frame that follows the noiseless evolution. 
The rotation about the SOI axis $R_{\hat{\mathbf n}_s}(q_0x_q(t))$ in $\mathbf D$ cancels against the same rotation in $\tilde U_0(t)$ (App.~\ref{app:noise}). In the qubit's local frame, with $\boldsymbol\Omega(0)\parallel\hat z$, the field is therefore dressed only by $P_\parallel{+}\mathcal DP_\perp$, and parked and shuttled qubits differ only by the tilt of their precession axis and by the path $\mathbf r_q(t)$ along which they sample the field. 
\begin{figure}[b]
    \centering
    \includegraphics[width=\linewidth]{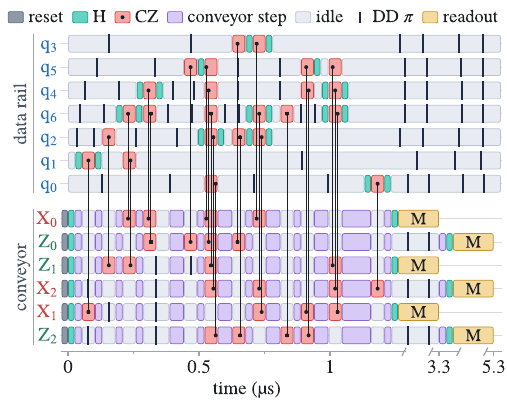}
    \caption{{\bf One syndrome-extraction round of the $[[7,1,3]]$ Steane code on the $2{\times}N$ device.} Ancilla is reset and prepared by an H, a CZ between data and ancilla is denoted by dots joined by a line. The H pulses around a data qubit's X-check CZs make them CNOTs. Between CZ layers the conveyor moves (28~ns per pitch). Ancillas are read in the X basis at the sensors in two stops of 2~$\mu$s. Dynamical decoupling (DD) $\pi$ pulses chosen for each parked window are shown. 
    }
    \label{fig:seround}
\end{figure}
For a parked qubit the spin precesses about the local quantization axis, so the longitudinal component of $(P_\parallel+\mathcal DP_\perp)\mathbf h$ stays fixed while the transverse components, which vary slowly, rotate at the Larmor frequency and average out. Idling and CZ gates therefore cause mainly dephasing. During a single-qubit pulse the drive rotates the qubit, so the same noise gives $X$ and $Z$ errors of equal size (App.~\ref{app:noise}). A shuttled qubit samples the field along its path. Its angles are therefore correlated with those of every qubit that comes within $\xi$ of its path within $\tau_c$, in particular the data qubits it visits. The field it sees also decorrelates within $\xi/v$, which reduces its dephasing (motional narrowing)~\cite{Langrock2023,Struck2024}. In addition, its precession axis is tilted with respect to the calibrated local axis, so part of its dephasing appears as transverse error.

{\it From the schedule to the noisy circuit.} The scheduler of Sec.~\ref{sec:mapping} gives every qubit a trajectory $\mathbf r_q(t)$, and divides the syndrome extraction circuit into layers (Fig.~\ref{fig:seround}). These layers consist of Hadamard pulses, shuttling of the check rail, CZ gates between aligned data and ancilla qubits, and the readout. The schedules are CZ-native: every ancilla is prepared by a Hadamard and read in the $X$ basis, and the Hadamard pulses that turn an $X$ check's CZs into CNOTs act on its data qubits, where pairs between consecutive CZs cancel. Within a layer every qubit undergoes a sequence of elementary operations, and each operation defines one segment. An error angle (Eq.~\eqref{eq:angle}) emanates from each segment, applied before its ideal operation. 
Note that, after each syndrome extraction round, the data qubits collect idling error, reduced by dynamical decoupling (Sec.~\ref{sec:results}), while the ancilla qubits are read out. Readout is by far the longest layer of a round because of slow measurement ($t_{\rm meas}{\gg} t_{\rm CZ}$, Table~\ref{tab:noise}).

Because each angle is linear in the Gaussian field $\mathbf h$, the $K$ angles of a circuit form a zero-mean Gaussian vector $\boldsymbol\theta$, fully described by its covariance matrix $\Sigma_{kl}{=}\langle\theta_k\theta_l\rangle$. Writing each angle as $\theta_k{=}\int dt\,\mathbf m_k(t)\cdot\mathbf h(\mathbf r_k(t),t)$, with $\mathbf m_k$ its weight from Eq.~\eqref{eq:angle} ($\theta_J$ is a difference of two such terms, at $\mathbf r_c$ and $\mathbf r_t$), Eq.~\eqref{eq:kernel} gives
\begin{equation}
\Sigma_{kl}{=}\sigma^2\!\iint\!dt\,dt'\,\mathbf m_k(t)\cdot\mathbf m_l(t')\,e^{-|\mathbf r_k(t)-\mathbf r_l(t')|/\xi}\,e^{-|t-t'|/\tau_c}.
\label{eq:sigma}
\end{equation}
The covariance is thus the two-point correlation integrated along the trajectories of the two segments and weighted by their noiseless evolution, so two angles are correlated when their segments pass within $\xi$ of each other within $\tau_c$. From the closed-form integrals, $\Sigma$ is built once per circuit and covers all rounds, so correlations across rounds are retained. To draw the noise of one shot, we factorize $\Sigma{=}LL^{\mathsf T}$ (Cholesky decomposition) and set $\boldsymbol\theta{=}L\mathbf g$, where $\mathbf g$ holds $K$ independent standard normal numbers, so that $\langle\boldsymbol\theta\boldsymbol\theta^{\mathsf T}\rangle{=}LL^{\mathsf T}{=}\Sigma$. Each shot then applies the error rotations of all segments, with these angles, between the ideal gates of the syndrome extraction circuit. The rotations of idle, shuttled and driven segments act on one qubit; a CZ segment adds the exchange rotation on $Z_1Z_2$.
Each shot is thus a Clifford circuit interleaved with small coherent rotations which can be non-Clifford, which we simulate exactly on an in-house developed state vector simulator for codes of up to about 24 qubits (App.~\ref{app:pauli-twirling-stochastic-conversion}). For all codes we also run its Pauli-twirled version (Sec.~\ref{sec:results}).
\begin{table}[htbp!]

\begin{ruledtabular}
\begin{tabular}{@{}lll@{}}
Parameter & Description & Value \\
\hline
$T_2^*$ & free-induction decay time & 3\,$\mu$s \\
$\tau_c$ & correlation time & 100\,$\mu$s \\
$\xi$ & correlation length & 200\,nm \\
$\ell_{\rm so}$ & spin-orbit length & 100\,nm \\
$a$ & dot radius & 40\,nm \\
$\mathcal D$ & Debye-Waller factor, $e^{-a^2/\ell_{\rm so}^2}$ & 0.85 \\
$|\boldsymbol\Omega(0)|/2\pi$ & Larmor frequency of a parked qubit & 190\,MHz \\
$\rho$ & relative exchange noise & 1\% \\
$t_{\pi/2}$ & single-qubit pulse & 25\,ns \\
$t_{\rm CZ}$ & CZ time, $\pi/J$ & 50\,ns \\
$t_\pi$ & decoupling pulse, $2t_{\pi/2}$ & 50\,ns \\
$t_{\rm meas}$ & readout time & 2\,$\mu$s \\
$t_{\rm prep}$ & preparation time & 25 ns \\
$v$ & shuttle velocity & 10\,m/s \\
$p_{\rm 1Q}$ & depolarizing error,single-qubit gate & $2.5\times10^{-4}$ \\
$p_\pi$ & depolarizing error,DD $\pi$ pulse & $2.5\times10^{-4}$ \\
$p_{\rm prep}$, $p_{\rm meas}$ & preparation and measurement errors & $10^{-3}$ \\
\end{tabular}
\end{ruledtabular}
\caption{Baseline parameters of the noise model, representative of planar Ge hole-spin qubits.}\label{tab:noise}
\end{table}
\section{Numerical results}
\label{sec:results}

We benchmark the codes of Table~\ref{tab:small_qldpc} using memory experiments~\cite{Dennis2002} under the noise model of Sec.~\ref{sec:noise}. Unlike commonly used circuit-level noise models controlled by a single physical error rate, our model determines the error of each operation from multiple device and noise parameters given in Table~\ref{tab:noise} and the schedule. Therefore, we cannot assess the QEC performance using a single parameter which determines the error strength of all locations, as usually done in memory experiments. We instead compare each code with an unencoded, {\it bare} qubit~\cite{Ofek2016,Sivak2023,Google2025} which is exposed to the same noise field for the duration of its syndrome extraction. We then compare the encoded information with the bare-qubit case and study how its performance depends on the schedule, the coherence of the errors and under the varying device parameters.

{\it The baseline errors and simulation.} Table~\ref{tab:noise} lists the baseline parameters used in this work, which are representative of hole spin qubits in Ge~\cite{Hendrickx2020,Hendrickx2021,Lawrie2023,Hendrickx2024sweet,Wang2024hopping,vanRiggelen-Doelman2024,PRXQuantum.5.020353}. A field with $T_2^*=3\,\mu$s dephases a parked qubit within a few microseconds, while one QEC cycle lasts 5 to $13\,\mu$s (Table~\ref{tab:small_qldpc}). Idle windows are protected with CPMG pulse sequences~\cite{Hahn1950,Viola1999,vanRiggelen-Doelman2024,Nguyen2026kLocalDD}, each pulse adding a depolarising error $p_\pi$. Shuttled qubits and the CNOT segments receive no decoupling pulses in our noise model (App.~\ref{app:dd}). At the baseline value of $\tau_c=100\,\mu$s, the Hahn-echo time is $T_2^{\rm echo}=17.9\,\mu$s, close to the measured values of Ge hole spins~\cite{Wang2024hopping, John2025}. The correlation length baseline value $\xi=200\,$nm is motivated by Refs.~\cite{Yoneda2022,AriasPRA2023}. The control error per decoupling $\pi$ pulse and per Hadamard gate is assumed $p_\pi=p_H=2.5\times10^{-4}$ at the baseline, which indicates single-qubit gate fidelity of 99.983\%~\cite{Hendrickx2024sweet,Wang2024hopping}. 
We consider circular heavy-hole dots of radius $a=40\,$nm, and spin-orbit length $\ell_{\rm so}=100\,$nm, originating from the cubic Rashba spin-orbit interaction. 

The syndrome extraction circuit is thereafter rendered to a collection of error rotations, calculated from the composite noise model above. The error rotations are not Clifford operations, so the circuits cannot be simulated with Clifford simulators like \texttt{Stim, CHP, Qiskit}~\cite{gidney2021stim, Aaronson2004CHP, qiskit2024}. While simulators that allow non-Clifford rotations scale exponentially in the number of non-Clifford angles in the circuit, making the scaling up of simulations infeasible ~\cite{Haenel2026Tsim,Bravyi2016,Bravyi2019,Hines2026beyondPauli,ConchelloVendrell2026plaquette,Myers2025generalnoise,Huang2026CAMPS}. We therefore simulate the coherent model on an in-house developed state vector simulator (App.~\ref{app:pauli-twirling-stochastic-conversion}). Moreover, we consider a locally {\it Pauli-twirled} model in parallel, where error rotations are replaced by the Pauli channel with the same local weights~\cite{GellerZhou2013,Gutierrez2016Coherent} (App.~\ref{app:pauli-twirling-stochastic-conversion}). In the Pauli-twirled model, the correlations of the error probabilities from the shared fluctuating field is preserved, while the coherence is removed. This model can be cheaply run on the Pauli-frame simulator and we use \texttt{Stim} for that. 

{\it Memory experiments.} We perform logical-X sector memory experiment preparing the data qubits in $|+\rangle$, run $d$ rounds of syndrome extraction, and finally measure the data qubits in the $X$ basis. We collect the syndrome data and decode that with the combination of Frontier \cite{Leverrier2026Frontier} and serial min-sum BP-OSD~\cite{Panteleev2021degeneratequantum,Roffe_LDPC_Python_tools_2022,Roffe2020} (min-sum-scaling of 0.625, 100 BP iterations, OSD-CS of order 2). The detector error model (DEM)~\cite{gidney2021stim} of each schedule's decoder is built from its ensemble-averaged local Pauli channels at the baseline and kept fixed during each parameter sweep. A shot fails when any logical observable is predicted wrong after decoding. The logical failure rate per round and per logical qubit is calculated from the fraction $P_L$ of failed shots: $\mathrm{LFR}=1-\left(1-P_L\right)^{1/(dk)}$~\cite{bravyi2024high,andersen2025small}, where \(d \text{ and } k\) denote the distance and number of logical qubits, respectively. 
For the bare qubit with failure probability $p_{\rm bare}$, which idles for the same duration $d\,T_{\rm cyc}$ as the encoded logical qubit(s), with same decoupling and SPAM errors, the logical failure rate is $\mathrm{LFR}_{\rm bare}=1-(1-p_{\rm bare})^{1/d}$. Encoding is advantageous when $\mathrm{LFR}<\mathrm{LFR}_{\rm bare}$, i.e. beyond the {\it break-even} point \cite{Google2025}.
\begin{figure}[t]
\centering
\includegraphics[width=\linewidth]{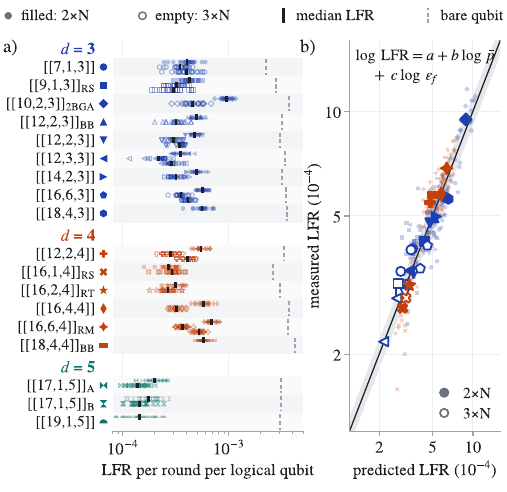}
\caption{{\bf Logical failure rate over certified schedules.}
(a) Individual points signify LFR of one schedule of a code, i.e. one of 20 distance-certified CNOT orders, with $10^5$ shots sampled. For each code, the rows from top to bottom show $2{\times}N$ (filled), $3{\times}N$ C-D-C and  D-C-D (open). Missing rows imply that the particular layout needs more than 54 dots (dashes in Table~\ref{tab:small_qldpc}). Black bars mark the median of each row, and the dashed line is the bare qubit idling for the same $d$ rounds on $2{\times}N$. (b) Typical LFR of the distance \(3 \text{ and } 4\) codes against the prediction of Eq.~\eqref{eq:formulaLFR}, fitted to the $2{\times}N$ codes (filled) and applied without refitting to $3{\times}N$ (open). The band indicates $\pm10\%$ fitting. Note that distance-\(5\) codes are not included in the fit due to the lack of data points.}
\label{fig:statistics}
\end{figure}
Using the Pauli-twirled model, Fig.~\ref{fig:statistics} depicts the LFR from $10^5$ shots per schedule, with end readout, for the codes in Tab.~\ref{tab:small_qldpc}. Note that, codes have many valid schedules which can be obtained by first choosing a distance-certified check order, and then optimizing the placement on the shuttling rails. We sample 20 such schedules for each code, and study LFR as a function of codes and scheduling (Fig.~\ref{fig:statistics}a). Within one code, the LFR of different schedules differs by a factor of $1.11$ (one standard deviation), while one standard deviation between codes is a factor of $1.60$ (App.~\ref{app:statistics}). Every code is found to perform better than the bare qubit at the baseline parameters, with the $d=5$ codes coming out as best performers. 

Importantly, Fig.~\ref{fig:statistics} also indicates that $3{\times}N$ layouts lower the median LFR by a factor of $0.64$ ($0.74$) on check-data-check (data-check-data) devices, owing to the shorter cycle time. The $[[16,1,4]]$ surface code is the only exception: its C-D-C cycle is longer (Tab.~\ref{tab:small_qldpc}), and its LFR rises by 7\%. The LFR  distribution is mostly explained by two quantities. The first is the averaged-noise structural estimate $\bar p$~\cite{ManesClaes2025}, which is the failure probability of the circuit to second order in its ensemble-averaged local channels, assuming an ideal decoder. The second is the field error per round $\epsilon_{\rm f}$, the summed error probability of all field segments divided by $d$. Considering the distance-3 and distance-4 codes, $\bar p$ alone explains 66\% of the variance between schedules. This is improved when $\bar p$ and $\epsilon_{\rm f}$ are considered together, which explains 97\% variance. The fit (Fig.~\ref{fig:statistics}b) on the $2{\times}N$ layout for all distance 3 and 4 codes together gives,
\begin{equation}
\log_{10}\mathrm{LFR}=-0.07+0.89\log_{10}\bar p+0.31\log_{10}\epsilon_{\rm f}.
\label{eq:formulaLFR}
\end{equation}
The fit predicts the median LFR of a code left out of the fit within a factor of 1.13 (rms; leave-one-out $R^2=0.84$). The differences between schedules within one code is explained by the fit with a slope of $1.03\pm0.10$, explaining 96\% of them. A simpler approximate fit is $\mathrm{LFR}\approx\bar p\,(\epsilon_{\rm f}/0.1)^{1/3}$. Eq.~\eqref{eq:formulaLFR} also predicts the median $3{\times}N$ LFR well (Fig.~\ref{fig:statistics}b), including the rise of the $[[16,1,4]]$ surface code. The ratio of $2{\times}N$ to $3{\times}N$ fitted LFR for each code largely follows the cycle time ratios of the two QD layouts. Distance- \(5\) codes are not included in the fit, since we only consider a few such codes. Besides, the second-order average-noise structural estimate $\bar p$ misses the leading logical fault term, therefore, given more distance-5 data, Eqn.~\ref{eq:formulaLFR} will require a refitting.

\begin{figure}[t]
  \centering
  \includegraphics[width=\columnwidth]{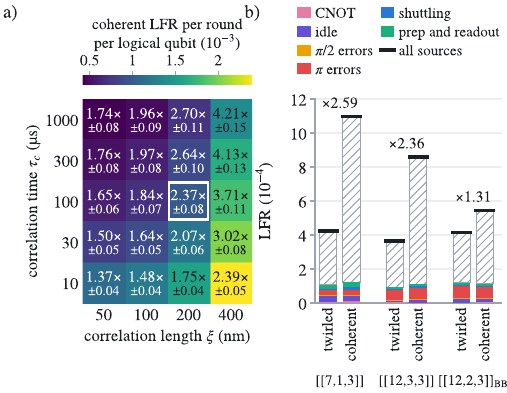}
  \caption{{\bf Coherent shared-field against its twirled noise model.}
  (a) Ratio of the logical failure rate (LFR) between coherent correlated noise model and its Pauli twirled version for the $[[7,1,3]]$ Steane code (label, with $1\sigma$ uncertainty) over the varying correlation length $\xi$ and time $\tau_c$, at fixed $T_2^* = 3 \mu s$ with $10^6$ shots for each point. As the ratio rises above unity, the Pauli-twirled model increasingly underestimates the LFR predicted by the coherent model. (b) Failures by individual source at the baseline for \([[7,1,3]]\) Steane, $[[12,3,3]]$ and the $[[12,2,3]]$ BB code. The factor on top of coherent bars denote the ratio of the coherent LFR to their Pauli-twirled counterparts. The hatched part is the remainder denoting failures from contribution of several sources. Most importantly it shows the detrimental effects of spatiotemporal correlations and coherence build-up~\cite{kam2026spatiotemporalpauliprocessesquantum}. \(10^5\) shots are taken for every case.}
  \label{fig:coherent}
\end{figure}
{\it Coherent versus Pauli-twirled model.} Fig.~\ref{fig:coherent}a compares the coherent and the Pauli-twirled model on the $[[7,1,3]]$ Steane code over correlation parameters $\tau_c=10$-$1000\,\mu$s and $\xi=50$-$400\,$nm. At $10^6$ shots, the coherent to Pauli-twirled LFR ratio ranges from 1.37 to 4.21 and is $2.37\pm0.08$ at the baseline. Rotations within a correlation length and a correlation time share their sign and add in amplitude rather than in probability (Appendix~\ref{app:coherent-accumulation}). The Pauli-twirled model adds in probability, and drops the cross-term while adding different rotations. So the coherent model fails more often when both $\xi$ and $\tau_c$ grow. At fixed $T_2^*$, a more static noise field (higher $\tau_c$) is removed more efficiently by decoupling. From $\tau_c{=}10\,\mu$s to $1000\,\mu$s, both the coherent and Pauli-twirled LFR fall, however, their ratio grows at the same time. 
Notably, the ratio saturates, within error, for $\tau_c\geq300\,\mu$s, where the field is nearly static over the memory ($d\,T_{\rm cyc}=15.7\,\mu$s for the Steane code). At $10^5$ shots, Fig.~\ref{fig:coherent}b splits the failures by source at the baseline for Steane, the $[[12,3,3]]$ check-deletion code and the $[[12,2,3]]$ BB code. Among the single sources, the errors of the decoupling pulses dominate for the $[[12,3,3]]$ and $[[12,2,3]]$ codes. For Steane code, idling, SPAM and decoupling pulse error have similar weights. No single field source shows a significant coherent penalty, however, the logical faults which combine several sources grows in the full-coherent model. All three codes stay below the bare qubit (dashed lines in Fig.~\ref{fig:statistics}a) at the baseline, by factors of 2.1--5.8, but at $\xi=400\,$nm and $\tau_c=1\,$ms the coherent Steane code is only 5\% below it. In the preceding analysis, we used only the Pauli-twirled model to obtain scheduling statistics for the larger codes, owing to the computational cost of full coherent simulations. This approximation is qualitatively motivated by results showing that ideal syndrome measurements can suppress logical coherence, with stronger suppression at larger code distances under suitable assumptions on the code and noise model~\cite{Beale2018Decoheres,Bravyi2018Coherent,Iverson2020}. However, this suppression does not by itself guarantee that physical-level Pauli twirling reproduces the logical error rates of the full coherent model. 

\begin{figure}[t]
  \centering
  \includegraphics[width=\linewidth]{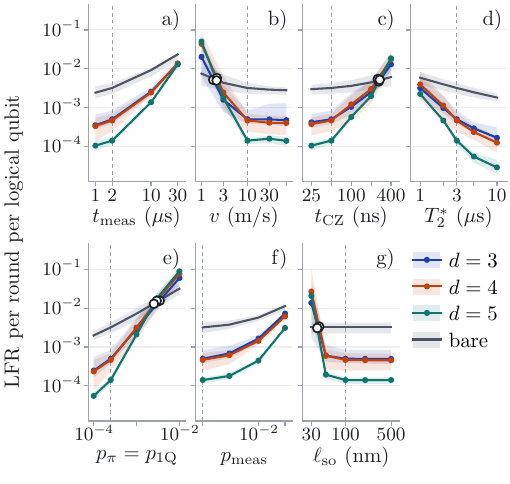}
  \caption{{\bf Device parameter sweeps.} Twirled LFR when parameters of Table~\ref{tab:noise} is varied around its baseline (dashed line), for distance \(3,4 \text{ and } 5 \) codes on $2{\times}N$. Each code runs on its median syndrome extraction schedule found from Fig.~\ref{fig:statistics}, with $10^5$ shots for every point. Lines are geometric means over the codes of each distance, and the grey band spans the bare qubits of all codes, with their geometric mean as the grey line. Open circles mark where the codes breach break-even.}
  \label{fig:trends}
\end{figure}

{\it Sensitivity to the device parameters.} Fig.~\ref{fig:trends} varies one parameter at a time around the baseline for all the codes on their $2{\times}N$ {\it median} LFR schedule of Fig.~\ref{fig:statistics}a. The schedules with the {\it minimum} LFR in Fig.~\ref{fig:statistics} show the same trends, with $\approx15$\% improvement. Parameters that lengthen the QEC cycle let the field act longer on every qubit. The readout dominates the cycle time (e.g. Fig.~\ref{fig:seround}), and as it grows from 1 to $30\,\mu$s, the advantage of the codes over the bare qubit shrinks from $\sim 8$ to 1.7, but all codes stay below the break-even (Fig.~\ref{fig:trends}a). The CZ cannot be refocused, and longer gates reach break-even at $\sim 260$ ns (Fig.~\ref{fig:trends}c). The steepest losses come from the moving ancillas, which are not decoupled. Below $\sim 2$ m/s shuttling speed, an ancilla lingers within each correlation length, so its phase is no longer averaged over independent regions of the field~\cite{Langrock2023,Struck2024}, and the codes fall behind the bare qubit (Fig.~\ref{fig:trends}b). A short spin-orbit length tilts the precession axis of a moving ancilla by $\arctan(q_0v/|\boldsymbol\Omega(0)|)$, while the Debye-Waller factor shrinks $|\boldsymbol\Omega(0)|$ (Sec.~\ref{sec:noise}). Near 40 nm SOI length, the tilt reaches about $45^\circ$ and turns most of the dephasing into transverse errors, breaching the break-even (Fig.~\ref{fig:trends}g). The field strength $T_2^*$ preserves break-even (Fig.~\ref{fig:trends}d) of all codes over the typical range~\cite{John2025}, while errors of the decoupling and Hadamard pulses enter every round many times and reach break-even at $3.4\times10^{-3}$ per pulse (Fig.~\ref{fig:trends}e). Readout errors up to $3\times10^{-2}$ are tolerated (Fig.~\ref{fig:trends}f).
\begin{figure}[t]
  \centering
  \includegraphics[width=\linewidth]{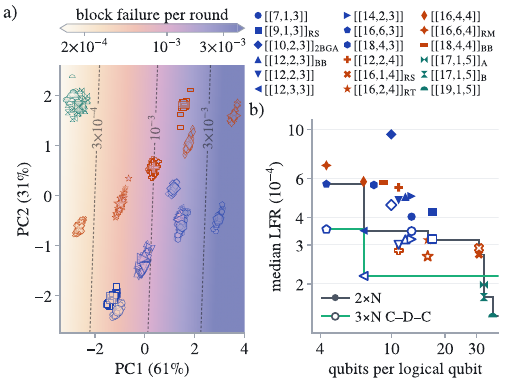}
  \caption{{\bf PCR and qubit budget.}
  (a) Codes in the plane of the first two principal components of the code features of Table~\ref{tab:pca}, on $2{\times}N$ device. The shading and the contours are the fitted block failures per round. Individual filled marker colors show the block failure rate per round from simulation. (b)Median LFR against the physical qubits per logical qubit, on $2{\times}N$ (filled) and $3{\times}N$ C-D-C (open). The steps connect the codes that have minimum LFR with fewest physical qubits per logical qubit on that QD layout.}
  \label{fig:pca}
\end{figure}

\begin{table}[t]
\begin{ruledtabular}
\begin{tabular}{lcc}
Feature & PC1 & PC2 \\
\hline
distance $d$ & \cellcolor{blue!18}-0.26 & \cellcolor{red!42}+0.61 \\
check weight & \cellcolor{red!28}+0.40 & \cellcolor{red!28}+0.41 \\
CNOTs per round per logical qubit & \cellcolor{blue!29}-0.43 & \cellcolor{red!27}+0.39 \\
logical qubits per qubit $k/(n+m)$ & \cellcolor{red!34}+0.49 & \cellcolor{red!1}+0.01 \\
cycle time $T_{\rm cyc}$ & \cellcolor{red!19}+0.28 & \cellcolor{red!38}+0.55 \\
structural estimate (uniform) & \cellcolor{red!36}+0.52 & \cellcolor{blue!0}-0.01 \\
\end{tabular}
\end{ruledtabular}
\caption{\label{tab:pca}Loadings of the standardised code features on the first two principal components, PC1 and PC2 carry 61\% and 31\% of the feature variance.}
\end{table}

{\it Code features and qubit budget.} Eq.~\eqref{eq:formulaLFR} predicts the LFR of distance 3 and 4 codes on a schedule from its simulated averaged noise. To identify which properties of a code set its Pauli-twirled LFR, we follow Ref.~\cite{Samadi2025} and analyse six features of all 18 codes on the $2{\times}N$ QD layout, including distance 5 codes. The  six features are: the code distance, the check weight, the CNOTs per round per logical qubit, the logical qubits per physical qubit, the cycle time and the structural estimate with uniform faults. These features are strongly correlated, such as the encoding rate and the structural estimate ($r=0.90$), so a regression cannot separate their effects. A principal component analysis~\cite{Jolliffe2002} instead finds the independent directions along which the codes differ (Table~\ref{tab:pca}). The main features of the two principal components are the following: PC1 (61\% of the variance) is a rate axis. It grows with the encoding rate, the structural estimate and the check weight, and falls with the CNOTs per logical qubit. PC2 (31\%) is a size axis that grows with the distance, the cycle time and the check weight. The LFR rises $3.9\times$ along PC1 and falls $1.6\times$ along PC2 (Fig.~\ref{fig:pca}a). Compact high-rate codes thus pay with a higher LFR per logical qubit, while a larger distance reduces LFR despite the longer cycle. Which side of this trade-off wins depends on the number of physical qubits available per logical qubit (Fig.~\ref{fig:pca}b). On $2{\times}N$ the best code for a given budget (including check and data qubits) changes from $[[16,6,3]]$ at 4.3 physical qubits per logical qubit to $[[12,3,3]]$ at 7 qubits per logical qubit, $[[16,2,4]]$ at 16, the $[[16,1,4]]$ surface code at 31 and $[[17,1,5]]_{\rm B}$ at 33. The $3{\times}N$ C-D-C layout is advantageous for high-rate codes, as it lowers the LFR of most $k\geq2$ codes to 0.48-0.64 of its $2{\times}N$ value, but helps the $k=1$ codes less (0.76-1.07). On C-D-C, $[[12,3,3]]$ reaches $2.2\times10^{-4}$ with merely seven physical qubits per logical qubit, performing better than the  surface code mapped onto $2{\times}N$ which uses 31 physical qubits per logical qubit, and worse only by a factor of 1.25 than the best $2\times 27$ code, $[[17,1,5]]_{\rm B}$ (33).

\section{Discussion and Conclusion}
\label{sec:discussion}
We have developed a general strategy to map stabilizer quantum codes onto near term \(2\times N\) and \(3 \times N\) spin-qubit devices. Using the strategy, we identified 18 small CSS codes and mapped them onto a device with at most 54 quantum dots. We develop a detailed theory of the noise model, capturing the imperfection of the semiconductor devices, and perform memory simulation of the codes. Our scheduling method keeps the audited circuit distance, while respecting the rigid motion of the conveyor and the few, slow readout sensors. The shared-noise model replaces independent error channels with a single correlated field. As a result, the correlations between neighboring qubits, between a shuttled ancilla and the data qubits it visits, and across SE rounds, are inflicted on the logical failure rate. Dynamical decoupling enters the noise model through a CPMG sequence chosen for every idling period (App.~\ref{app:dd}). At parameters representative of planar Ge hole spins (Table~\ref{tab:noise}), every code operates below the break-even, by a factor of 4-10 for the distance 3,4 codes and 16-21 for the distance 5 codes (Fig.~\ref{fig:statistics}). The choice of code matters far more than the choice of schedule: the code carries 90\% of the variance of $\log_{10}\mathrm{LFR}$ and the schedule 4.5\% (Table~\ref{tab:variance}).

The trilinear layouts predict lower LFR than $2{\times}N$, mainly through their shorter cycle. They also facilitate high-rate codes better, e.g. $[[12,3,3]]$ on C-D-C, with seven physical qubits per logical qubit, produces LFR below the $[[16,1,4]]$ surface code mapped on $2{\times}N$  (31 physical qubits per logical qubit) and within a factor of 1.25 of the best $2\times 27$ code, $[[17,1,5]]_{\rm B}$ (33). We also found that coherent errors produce more detrimental effect than their Pauli-twirled counterparts, with most LFR contribution coming from faults that combine various noise sources. The parameter sweeps (Fig.~\ref{fig:trends}) demonstrate that the codes tolerate the measured ranges of $T_2^*$, readout time and readout error, but need shuttling faster than about 2\,m/s, CZ gates shorter than about 260\,ns, pulse errors below $3\times10^{-3}$ and a spin-orbit length above 40\,nm. The long readout, the slowest operation in a round, becomes affordable once the waiting qubits are dynamically decoupled (App.~\ref{app:dd}), even a 30\,$\mu$s readout leaves every code below the break-even. With decoupling, reading all checks at the end of the round is also slightly better than interleaving the readout with the CNOTs (App.~\ref{app:statistics}).

\begin{figure}[ht!]
    \centering
    \includegraphics[width=\linewidth]{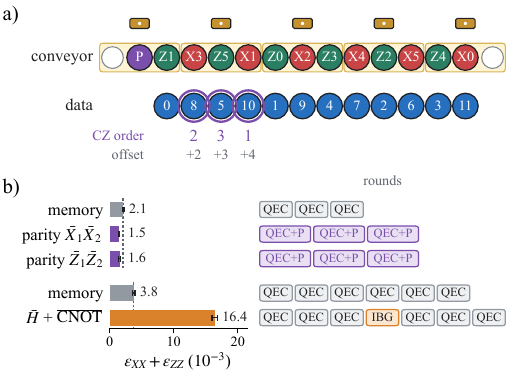}
    \caption{{\bf Logical parity measurement on the $[[12,2,3]]$ BB code on the $2{\times}N$ device.} a) The parity $\bar X_1\bar X_2=X_5X_8X_{10}$ measured by one more ancilla P on the conveyor, which meets $q_{10}$, $q_8$ and $q_5$ (CZ order 1, 2, 3) at conveyor offsets the schedule already uses, and is read with the first readout batch. b) Summed failure probability $\epsilon_{XX}+\epsilon_{ZZ}$ of the logical parities $\bar X_1\bar X_2$ and $\bar Z_1\bar Z_2$, each from its own run. {\bf QEC}: a syndrome-extraction round, {\bf QEC+P}: a round that also measures the parity with P; and {\bf IBG}: the in-block gates, i.e. the logical $\bar H$ and $\overline{\rm CNOT}$~\cite{andersen2025small} applied to the data qubits of the block between rounds. For the parity measurements and the in-block gates, $\epsilon_{XX}+\epsilon_{ZZ}$ is the error of the logical Bell pair they make; the memory runs make no Bell pair and give the error of the rounds alone (dashed lines). Results from averaged one-field model at the baseline, $10^5$ shots per run.}
    \label{fig:logical}
\end{figure}

Notably, the same device can run logical operations. We consider the $[[12,2,3]]$ BB code on the $2{\times}N$ layout. {\it In-block} Clifford circuits for this code~\cite{andersen2025small} pause the QEC rounds and couple data qubits of the same block, which on our layouts can be done via conveyor ancillas. They are, however, not fault-tolerant, and a logical Bell pair made by their Hadamard and CNOT circuits carries an error of $1.6{\times}10^{-2}$, against $3.8{\times}10^{-3}$ for the same six rounds of syndrome extraction (Fig.~\ref{fig:logical}b). A transversal CNOT between two neighboring blocks of 12 data qubits is fault-tolerant and takes a single conveyor shift of offset 12, but that exceeds the $2\times 27$ device, and it does not entangle the two logical qubits within a block. A logical parity measurement, in contrast, fits into the syndrome extraction rounds themselves (Fig.~\ref{fig:logical}a). One extra ancilla rides the conveyor with the checks, and meets the three data qubits of $\bar X_1\bar X_2=X_5X_8X_{10}$ (or $\bar Z_1\bar Z_2=Z_1Z_5Z_{10}$) at shuttling offsets as per the schedule, and is read with the first finishing checks. The scheduler of Sec.~\ref{sec:mapping} places it with three more CZs per round at the cost of one/two more dots, and the circuit distance remains 3. Repeated in each of 3 rounds, it prepares a logical Bell pair with an error of $1.5$--$1.6{\times}10^{-3}$, lesser than error of three rounds of syndrome extraction. A parity measurement is less general than a CNOT: it entangles a product state but does not act on arbitrary logical states. For general logical operations, lattice-surgery schemes \cite{horsman2012surface, Cohen:22}, combined with magic-state injection and distillation \cite{BravyiKitaev2005}, provide a framework for universal fault-tolerant quantum computation. Within Pauli-based computation \cite{Litinski2019,Bravyi2016Trading}, quantum algorithms can be expressed in terms of logical Pauli measurements and magic-state resources. These approaches offer a potential route to universal computation in our architecture, however, their implementation, fault tolerance, and resource requirements remain to be investigated in future work.

Our simulations show that Pauli twirling underestimates the LFR in the regimes studied, in agreement with previous works~\cite{Gutierrez2016Coherent,Bravyi2018Coherent}. It has been shown that coherence at the physical scale can be suppressed at the logical scale by encoding under ideal syndrome extraction~\cite{Beale2018Decoheres,Iverson2020}. However, in the presence of spatiotemporal correlations and a faulty syndrome extraction circuit, it is still unclear how coherence at the logical scale behaves. Encouragingly, recent results have shown that architectures based on qLDPC codes are fault-tolerant under general local circuit noise, including coherent errors~\cite{Christandl2025GeneralNoise}. However, determining QEC performance metrics to sufficient precision remains essential, as these metrics underpin resource estimates for quantum algorithms. Several recent resource estimates for RSA factoring and Fermi–Hubbard simulation rely on stochastic circuit-level noise models \cite{webster2026pinnacle, gidney2025factor, Apel2026FermiHubbard, yoder2025tour, Bourdoncle2026BiplanarSPOQC}. Quantifying how device-specific coherent and spatiotemporally correlated noise modifies these estimates remains an important task. 

At present, simulating coherent errors requires substantial computational resources, limiting the code sizes we can study. Alternative simulation methods, such as those in Refs.~\cite{Darmawan2017TensorNetworks,LeBlond2025CoherentCircuitNoise}, are therefore needed to study larger codes and further clarify the relationship between the shared-field coherent noise model and its Pauli-twirled counterpart. Several simplifications in the current noise model will be updated in future work. First, our noise field has a single correlation time, whereas the noise field in quantum dots has a $1/f$ spectrum, a superposition of OU fields over many decades of $\tau_c$~\cite{RevModPhys.86.361,Bergli2009}. Noise dominated by a few strongly coupled fluctuators further requires non-Gaussian statistics~\cite{PhysRevResearch.6.033175,Galperin2006}. Secondly, the decoupling is idealized and we force an even number of pulses into every idle stretch, so that each qubit is back in its own frame at its next gate. An odd count leaves a known $X$ on the qubit, which could instead be tracked in software like any Pauli frame; each window would then keep its best CPMG pulse count (App.~\ref{app:dd}). Additionally, the steepest loss in LFR is actually from varying shuttling speed (Fig.~\ref{fig:trends}b), which could be improved by decoupling pulses during slow shuttling of ancillas. Thirdly, leakage, crosstalk and coherent calibration errors are not included, nor are transport errors other than the field, such as orbital or valley excitations during shuttling. Lastly, the simulations do not yet scale to large codes. The coherent model runs on a state vector, which limits it to about 24 qubits, and the covariance matrix grows with the number of segments. A long readout with many pulses (e.g. the 30 $\mu$s point in Fig.~\ref{fig:trends}a) is already expensive. Codes such as $[[144,12,12]]$ BB, which needs about 400 dots, will possibly require several conveyors read out in parallel, approximate samplers for the coherent rotations, and a structured or low-rank factorization of $\Sigma$. The flexibility of the conveyor belt architecture considered here suggest room for improved fault tolerant processing by co-designing new high-rate qLDPC codes for the layout, stabilizer readout, and logical instruction sets simultaneously~\cite{yang2026designer}.

\section{Acknowledgment}
O.C. is supported by the Sydney Quantum Academy (SQA). O.C. acknowledges NCCR mobility grant and SQA career development funds which supported his visit to Basel, laying the foundation of this collaboration. This work was also supported by the Swiss National Science Foundation and NCCR SPIN (Grant No. 51NF40-225153). The authors at KFUPM acknowledge the Deanship of Research and the Quantum Center at KFUPM for the support received under Grant Nos. CUP25102 and INQC2600, respectively. Some calculations were performed at sciCORE (http://scicore.unibas.ch/) scientific computing center at the University of Basel. 
The authors acknowledge the use of OpenAI’s ChatGPT and Anthropic’s Claude as auxiliary tools for technical discussions, coding assistance, verification of calculations, and manuscript preparation. All scientific results and conclusions were independently verified by the authors.

\vspace{0.3in}

\section{Data availability}
The datasets analyzed during the current study are either generated from the authors' in-house simulation tools, or obtained from the analytical formalism. Datasets are not publicly available, but are available from authors on reasonable request.
\bibliographystyle{apsrev4-1}
\bibliography{references}

\clearpage

\appendix

\section{The rail scheduler}
\label{app:scheduler}

The scheduler turns a CSS code, given by its check matrices $H_X$ and $H_Z$, and one certified CNOT order into a
placement of the qubits on the rails and a time-resolved schedule. It never changes the order, so every schedule
keeps the order's circuit distance. It works in three steps: the fewest dots per rail (an exact optimisation), the
placement and timing at that width (a heuristic search), and the joining of rounds.

\subsection{Device and notation}

A device has parallel rails of $W$ dots at pitch $\ell=280$\,nm (four clavier gates), $\ell_r=150$\,nm apart. Data
qubit $q$ is parked at column $c_q$ of a data rail. Check $i$ rides a conveyor in slot $s_i$; when the conveyor is
displaced by $p$ pitches, its ancilla sits at column $s_i+p$, and every ancilla must stay on the rail,
$0\le s_i+p\le W-1$. All ancillas of one conveyor move together. A CZ between check $i$ and data qubit $q$ needs them
in the same column, i.e.\ the conveyor at displacement
\begin{equation}
p_{iq}=c_q-s_i .
\label{eq:pij}
\end{equation}
A placement therefore fixes, for every CNOT of the code, the one conveyor position at which it can happen, and a
schedule is a path $p(t)$ of the conveyor through these positions, with stops. Readout sensors sit beside the outer
rails at dots $1,4,7,\dots$ and reach one dot to either side, so an ancilla at column $x$ is read by sensor
$\lfloor x/3\rfloor$, which reads $\kappa$ ancillas per stop. The timing constants are those of Table~\ref{tab:noise}.

\paragraph*{Layouts.} On $2\times N$ one conveyor carries every check next to one data rail. On C--D--C the $X$
checks ride one conveyor and the $Z$ checks the other, on either side of the data rail; the two conveyors move
independently and each is read on its own side. On D--C--D every check rides the middle conveyor between two data
rails, and sensors on both sides reach it ($\kappa=2$). A \emph{small lab} has rails only as long as the code needs and
only the sensors those rails need; the fixed devices are $2\times27$ and $3\times18$ dots.

\subsection{Certified CNOT orders}

A CNOT order lists, for every check, the sequence of its data qubits and, for every data qubit, the sequence of its
checks. Each code starts from a pool of orders: its certified order~\cite{zhang2026optimal}, orders from a local search
around it, and orders of two further constraint-solver schedules on permuted checks and data qubits. Every order is
audited in a $d$-round $X$-memory circuit with uniform $10^{-3}$ Pauli faults on gates, preparation, measurement and
idling, in Stim~\cite{gidney2021stim}: its circuit distance is computed exactly up to weight-three fault sets, and a
larger value is recorded as a lower bound. Up to 150 orders that reach the certified distance enter the pool.

\subsection{Step 1: the fewest dots per rail}

With every rail packed (data qubits in columns $0,\dots,n-1$, the $m_r$ ancillas of conveyor $r$ in slots
$0,\dots,m_r-1$), conveyor $r$ must travel between $p_r^-=\min p_{iq}$ and $p_r^+=\max p_{iq}$ over its CNOTs, and
the device must span
\begin{equation}
W=\max\{n-1,\,\max_r(p_r^++m_r-1)\}-\min\{0,\,\min_r p_r^-\}+1 .
\label{eq:width}
\end{equation}
CP-SAT~\cite{CPSAT} minimises $W$ over the integer columns $c_q$ and slots $s_i$, with all data columns different and
all slots of one conveyor different (on D--C--D, all (rail, column) pairs different), and returns the optimum with a
proven lower bound. This width sets the dot count $N_{\rm D}$ of Table~\ref{tab:small_qldpc}, and it bounds the
largest offset $R=\max|p_{iq}|$, the largest displacement from rest any CNOT needs.

\subsection{Step 2: placement and timing at that width}

\paragraph*{Seed placements.} At the optimal width, CP-SAT returns four placements (different random seeds) that
minimise $M R+\sum_r(p_r^+-p_r^-)$, with $M$ larger than any travel sum: the smallest largest offset first, then the
shortest conveyor travel.

\paragraph*{Timing of one placement.} The schedule is simulated event by event. A CZ $(i,q)$ is \emph{ready} once
the previous CZ of check $i$ and the previous CZ of data qubit $q$ in the order are done; if $q$ switches between an
$X$-check and a $Z$-check partner, one Hadamard ($t_{\pi/2}$) must also fit in between. With the conveyor at
displacement $p$, every ready CZ with $p_{iq}=p$ runs in one stop of $t_{\rm CZ}$. Moving between stops takes
$|\Delta p|\,\ell/v$. The next stop is chosen by one of two routes, and the better schedule is kept: the earliest-ready
CZ next (greedy), or a sweep through the layers of the order, nearest position first in the current direction. CZs at
the paused position may run during a readout.

\paragraph*{Readout as a matching.} A readout plan of one conveyor is a list of stops, each given by its displacement
modulo three and the checks read there. At displacement $p$, check $i$ is in sensor window $\lfloor(s_i+p)/3\rfloor$,
and a window reads at most $\kappa$ ancillas per stop. Assigning the checks to (stop, window) places is a bipartite
matching. The plans with the fewest stops for which a complete matching exists are found by augmenting paths. With
end readout all checks are read after the conveyor's last CZ. With interleaved readout a check is read at the first
stop after its CZs, and one stop more than the minimum is allowed. Each stop lasts one Hadamard plus $t_{\rm meas}$.

\paragraph*{Ranking.} For check $i$ let $t^{\rm first}_i$ and $t^{\rm last}_i$ be the start of its first and the end
of its last CZ, and $t^{\rm ro}_i$ the start of its readout. Its \emph{storage} $L_i=t^{\rm ro}_i-t^{\rm first}_i$
is the time it carries syndrome information, and its \emph{wait} is $w_i=t^{\rm ro}_i-t^{\rm last}_i$. Schedules are
compared lexicographically by
\begin{equation}
\Bigl(\max_i L_i,\;\textstyle\sum_i L_i,\;T,\;\sum_i w_i,\;\max_i w_i,\;R\Bigr),
\label{eq:rank}
\end{equation}
where $T$ is the time of the round. Storage comes first because an ancilla collects errors over the whole of it,
including shuttling and waits that are not decoupled. At a fixed width a larger $R$ costs no dots, and its shuttling
already appears in the storage and the time, so $R$ only breaks ties.

\paragraph*{Local search.} From the four best placements, a local search swaps two data columns (gaps included) or
two slots of one conveyor and keeps a swap if Eq.~\eqref{eq:rank} improves: 40 steps when screening a pool, and 400
steps together with 1000 moves of single checks between readout stops for the four best orders. The width is proven
minimal, but the timing is not: the search is heuristic.

\subsection{Rounds}

Run round by round, a round returns the conveyors to rest in $T_{\rm return}$ and resets the ancillas in
$t_{\rm reset}$, so $T_{\rm cyc}=T_{\rm ext}+T_{\rm return}+t_{\rm reset}$. Run continuously, a check read in round $k$
starts round $k+1$ once it is reset and given its Hadamard, while other checks finish round $k$; on each data qubit,
round $k$ finishes before round $k+1$ starts, and $T_{\rm cyc}$ is the time of the $d$ rounds divided by $d$. Later
rounds may take a different order from the pool, but such a mixture is a new circuit and is kept only if its own
audited distance reaches the certified one.

\section{Noise model details}
\label{app:noise}

\subsection{Segments and idle stretches}

The schedule is cut into layers at every conveyor stop, move, CZ group and readout. Within a layer each qubit has one
segment per elementary operation: idling, moving, a Hadamard pulse, or one of the three parts of a CNOT. A qubit's
idling and moving between two of its own gates form one \emph{idle stretch}, whose field integrals are summed into one
rotation before any twirling, so that the twirled model does not cut correlated dephasing into independent pieces.
Ancillas being read out collect no field error; data qubits and waiting ancillas keep collecting it, in particular
during every readout.

\subsection{The spin--orbit frame}

\paragraph*{Debye--Waller factor.} The gauge transformation of Sec.~\ref{sec:noise} rotates the spin by
$R_{\hat{\mathbf n}_s}(q_0x)$ at position $x$~\cite{PhysRevB.67.115324,PRXQuantum.5.020353}. A hole is spread over its
dot, so the rotation is averaged over the orbital density. For a Gaussian orbital with $\langle x^2\rangle=a^2/2$ the
component along $\hat{\mathbf n}_s$ is unchanged, and the two perpendicular components are multiplied by
$\langle\cos q_0x\rangle=e^{-q_0^2a^2/4}=e^{-a^2/\ell_{\rm so}^2}$ for $q_0=2/\ell_{\rm so}$. This gives
$\mathcal D(x)=R_{\hat{\mathbf n}_s}(q_0x)(P_\parallel+\mathcal DP_\perp)$ of Eq.~\eqref{eq:dressed}, acting equally on
the applied and the noise field.

\paragraph*{Co-winding frame and tilt.} For a qubit moving at velocity $v$, $x(t)=x_0+vt$, the transformation
$W(t)=\exp[i(\theta_0+q_0vt)\hat{\mathbf n}_s\cdot\boldsymbol\sigma/2]$ removes the winding of the local axis, and
$\tilde H_w=W\tilde H_0W^\dagger+i\dot WW^\dagger$ contains the extra term $-\tfrac12 q_0v\,\hat{\mathbf
n}_s\cdot\boldsymbol\sigma$. A moving qubit therefore precesses about $\boldsymbol\Omega(0)-q_0v\,\hat{\mathbf n}_s$,
tilted from the calibrated axis by
\begin{equation}
\alpha=\arctan\frac{q_0 v}{|\boldsymbol\Omega(0)|},\qquad |\boldsymbol\Omega(0)|=\mathcal D\,\omega_B ,
\label{eq:tilt}
\end{equation}
for an applied field perpendicular to $\hat{\mathbf n}_s$. The part $\cos\alpha$ of its dephasing joins its idle
stretch; the part $\sin\alpha$ is transverse, turns with the Larmor phase, and is kept as its own error location. At
the baseline $\alpha=9.5^\circ$. Because $\mathcal D$ also shrinks $|\boldsymbol\Omega(0)|$, the tilt grows quickly at
short spin--orbit lengths, $28.5^\circ$ at $\ell_{\rm so}=50$\,nm, $44^\circ$ at 40\,nm and $70^\circ$ at 30\,nm,
which is the origin of the break-even near 40\,nm in Fig.~\ref{fig:trends}(g).

\paragraph*{Why the SOI rotation drops out of the error angles.} In Eq.~\eqref{eq:angle} the noiseless propagator
$\tilde U_0(t,t_0)$ contains the same position-dependent rotation $R_{\hat{\mathbf n}_s}(q_0x_q(t))$ as
$\mathcal D(x_q)$, through $W^\dagger(t)$. In the product $\tilde U_0^\dagger\mathcal D\,\mathbf h\,\tilde U_0$ the two
rotations cancel, so in the qubit's local frame the field is dressed only by $P_\parallel+\mathcal DP_\perp$, and a
parked and a moving qubit differ only by the tilt $\alpha$ and the path along which they sample the field.

\subsection{Errors of gates}

\paragraph*{Hadamard pulses.} A Hadamard is a $\pi/2$ rotation about $y$ of duration $t_{\pi/2}$. In the frame that
follows the pulse, a longitudinal field component turns linearly from $z$ towards $x$; averaging $\cos\phi$ and
$\sin\phi$ over $\phi\in[0,\pi/2]$ gives the error angles $\boldsymbol\theta=F\,(2/\pi)(-1,0,1)$ for a quasi-static
field integral $F$. A pulse therefore produces $X$ and $Z$ errors of equal size. Every Hadamard, standalone or inside a
CNOT, is followed by a depolarizing error $p_{1Q}$ for imperfections not caused by the field.

\paragraph*{CZ gates and correlated exchange noise.} During the CZ only the $ZI$ and $IZ$ parts of each qubit's field
survive. The exchange $J$ is set by the barrier and by the separation and detuning of the two dots. Charge noise,
which also produces the field $\mathbf h$, moves the dots: a common shift of both dots leaves $J$ unchanged to first
order, while a relative shift changes it~\cite{PhysRevB.59.2070,PhysRevLett.96.100501,PhysRevResearch.2.033036}.
We therefore take the exchange fluctuation proportional to the difference of the fields at the two qubits,
$\delta J=\chi\,\hat{\mathbf c}\cdot[\mathbf h(\mathbf r_c)-\mathbf h(\mathbf r_t)]$, with $\hat{\mathbf c}$ along the
dephasing direction~\cite{TangGate2026}. It adds the rotation $e^{-i\theta_JZ_1Z_2/2}$ with
$\theta_J=\tfrac12\int_{\rm CZ}\delta J\,dt$, and $\chi$ is fixed by the relative exchange noise,
$\mathrm{std}(\theta_J)=\rho\pi/2$ for a quasi-static field. The $ZZ$ error is thus correlated with the two qubits'
own dephasing during the gate and, through $\xi$ and $\tau_c$, with every other error near them; it vanishes for a
field that is equal at both dots.

\paragraph*{SPAM.} Preparation and measurement errors are independent: an $X$ after every reset with probability
$p_{\rm prep}$, and a flipped record with probability $p_{\rm meas}$.

\subsection{Calibration of the field}

One field with one amplitude acts on every segment. For a parked qubit the dephasing angle over a window $[0,w]$ has
variance $A^2I_0(w)$, with
\begin{equation}
I_n(w)=\int_0^w\!\!\int_0^w y_n(t)\,y_n(t')\,e^{-|t-t'|/\tau_c}\,dt\,dt' ,
\label{eq:In}
\end{equation}
where $y_n(t)=\pm1$ changes sign at each of $n$ $\pi$ pulses (App.~\ref{app:dd}) and $y_0=1$. Free evolution gives
$I_0(w)=2\tau_c^2(w/\tau_c-1+e^{-w/\tau_c})$. The amplitude $A=\sigma|(P_\parallel+\mathcal
DP_\perp)\hat{\boldsymbol\Omega}|$ is fixed by $A^2I_0(T_2^*)=2$, so that the free-induction decay $e^{-A^2I_0/2}$ of
a parked qubit reaches $1/e$ at $T_2^*$; at the baseline $A=4.74\times10^{-4}$\,rad/ns, within 0.5\% of the
quasi-static $\sqrt2/T_2^*$. The Hahn-echo time is then an output, $A^2I_1(T_2^{\rm echo})=2$: for $T_2^*=3\,\mu$s it is
8.8\,$\mu$s at $\tau_c=10\,\mu$s, 17.9\,$\mu$s at the baseline 100\,$\mu$s and 38\,$\mu$s at 1\,ms. A field fitted this
way to the measured $T_2^*$ and Hahn echo of Ref.~\cite{Wang2024hopping} also reproduces their CPMG-512 coherence time.
When $\tau_c$ is varied (Fig.~\ref{fig:coherent}) $T_2^*$ is held fixed, so the echo time changes with it.

\section{Dynamical decoupling}
\label{app:dd}

\paragraph*{Windows.} Within an idle stretch, a \emph{parked window} is an interval during which the qubit stays at
one dot. A data qubit never moves, so each of its stretches is a single window, from one CZ to the next or through a
readout. An ancilla's stretch is cut by the conveyor moves into many short windows: the CZ stops of other ancillas and
the waits for a sensor. Moves receive no pulses.

\begin{figure}[htbp!]
\includegraphics[width=\linewidth]{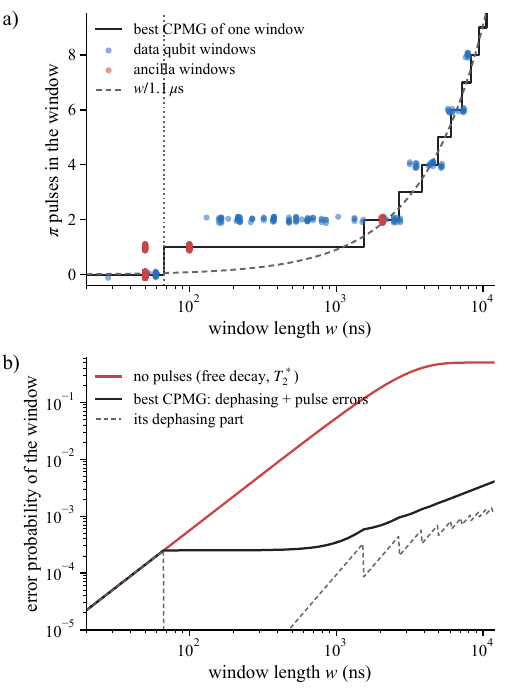}
\caption{\textbf{Dynamical decoupling in the model.}  (a) Pulses in one window against its length: the best CPMG of
Eq.~\eqref{eq:window} (line), its linear growth $w/w_\pi$ (dashed), the threshold $w_0$ for one pulse (dotted), and every parked window of the [[12,2,3]] BB code over three rounds (dots, jittered); dots above the line received one extra pulse to give their stretch an even total. (b) The error of a parked window with no pulses (free decay at $T_2^*$) and with its best CPMG, and the dephasing part of the latter. Table~\ref{tab:noise} parameters throughout.}
\label{fig:cpmg}
\end{figure}

\paragraph*{The best CPMG of one window.} A window of length $w$ receives $n$ $\pi$ pulses at $t_k=(k-\frac12)w/n$,
$k=1,\dots,n$ (CPMG; $n=1$ is a Hahn echo), and at most $\lfloor w/t_\pi\rfloor$ fit. The model chooses the $n$ that
minimises the window's error
\begin{equation}
\varepsilon(w,n)=\tfrac12\bigl[1-e^{-A^2I_n(w)/2}\bigr]+\tfrac34\bigl[1-(1-\tfrac43p_\pi)^n\bigr],
\label{eq:window}
\end{equation}
dephasing plus the depolarizing error of $n$ pulses. For $w\ll\tau_c$, $A^2I_0\simeq A^2w^2$ without pulses and
\begin{equation}
A^2I_n(w)\simeq\frac{A^2w^3}{6\,\tau_c\,n^2},\qquad n\ge1 ,
\label{eq:cpmgvar}
\end{equation}
while the pulses cost $\simeq np_\pi$: any pulse removes the static part of the field, and the rest falls as $1/n^2$.
Two consequences follow [Fig.~\ref{fig:cpmg}(a)]. A first pulse pays off once the free dephasing error $A^2w^2/4$
exceeds $p_\pi$, above $w_0=2\sqrt{p_\pi}/A\approx67$\,ns, so most ancilla waits at other ancillas' CZ stops get no
pulse. Above that, minimising $A^2w^3/(24\tau_cn^2)+np_\pi$ gives a count that grows linearly with the window,
\begin{equation}
n^\star\simeq\frac{w}{w_\pi},\qquad w_\pi=\Bigl(\frac{12\,\tau_c\,p_\pi}{A^2}\Bigr)^{1/3}\approx1.1\,\mu{\rm s},
\label{eq:nstar}
\end{equation}
about one pulse per microsecond at the baseline. The window's error is then $\simeq\frac32n^\star p_\pi$: for a
2\,$\mu$s readout wait $6.9\times10^{-4}$, against 0.18 for free decay [Fig.~\ref{fig:cpmg}(b)].

\paragraph*{Even pulse counts.} Each idle stretch holds an even number of pulses, so that the qubit is back in its
own frame at its next gate. After every window has its best $n$, a stretch with an odd total changes by $\pm1$ pulse
the one window whose error changes least. A data qubit's windows of 67\,ns--1.6\,$\mu$s, whose best count is one,
therefore get two; on an ancilla the extra pulse usually lands in a short window that had none. An odd count would
instead leave a known $X$ that could be tracked in software, and each window could keep its best count. The pulses'
depolarizing errors of a stretch are applied together at its start; within a stretch there are no gates, so a Pauli
error anywhere in it acts the same at its end.

\paragraph*{Instantaneous pulses.} The pulses are instantaneous for the field: the field acts through the whole
window and changes sign at each pulse, and the duration $t_\pi$ only limits how many pulses fit. A real $\pi$ pulse
rotates the qubit through the field, which turns part of the longitudinal field into a transverse error, of angle
$\simeq(2t_\pi/\pi)\,\delta$ for a quasi-static detuning $\delta$: 0.015\,rad at the baseline, or a probability of
$5.7\times10^{-5}$, a quarter of $p_\pi$, if it stood alone. Consecutive pulses of a CPMG train turn the qubit through
opposite halves of the circle, so these transverse errors alternate in sign and cancel in pairs while the field
changes little between pulses ($\tau_c\gg w/n$). We checked this with the window errors computed for finite 50\,ns
pulses, weighting the field by the cosine and sine of the accumulated rotation: for the even counts of the model they
differ from the instantaneous result by less than 0.1\% over windows of 0.1--5\,$\mu$s. The approximation would fail
for unpaired pulses, for pulse spacings comparable to $t_\pi$, or for noise that changes between pulses.

\paragraph*{Pulse calibration errors.} Amplitude and phase errors of the pulses are not produced by the field and
enter only through $p_\pi$. In a CPMG train a systematic amplitude error accumulates coherently for the spin component
perpendicular to the pulse axis; phase-alternating sequences such as XY4 or XY8 cancel it to first order, and
randomised pulse phases turn the remainder into a stochastic error, which is what $p_\pi$ describes.
Figure~\ref{fig:trends}(e) shows that the codes stay below break-even up to $2.5$--$3.5\times10^{-3}$ per pulse, ten
times the baseline.

\paragraph*{An example.} 
For the [[12,2,3]] BB code over its three rounds (dots in Fig.~\ref{fig:cpmg}(a)), the model places 582 pulses in 840 parked windows of 327 idle stretches, and the parity rule changes 164 stretches by
one pulse. A data qubit receives 11.7 pulses per round, most of them while the checks are read; an ancilla receives
4.5, because its median window lasts 50\,ns and only its waits for a sensor are decoupled.

\section{Coherent, twirled and averaged models}
\label{app:pauli-twirling-stochastic-conversion}

All field angles of a circuit form one Gaussian vector, drawn per shot as $\boldsymbol\theta=L\mathbf g$ with
$\Sigma=LL^{\rm T}$ (Sec.~\ref{sec:noise}). The same draw drives three models.
\begin{itemize}
\item \emph{Coherent:} the rotations are applied on a state vector between the ideal Clifford gates, with the gates
fused per qubit and per CZ pair and one shot per thread. This is feasible up to about 24 qubits: on a laptop,
$10^5$ Steane shots take about a minute, a shot of [[12,3,3]] (21 qubits) 0.4\,s and one of [[12,2,3]] (24 qubits)
about 4\,s.
\item \emph{Locally twirled:} each rotation is replaced by its Pauli channel, Eq.~\eqref{eq:local-pauli-twirl},
conditioned on the same draw, and sampled with Stim's Pauli-frame simulator~\cite{gidney2021stim}. Each draw is used once
in each model (paired shots), which removes most of the shot noise from their ratio [Fig.~\ref{fig:coherent}(a)].
\item \emph{Averaged:} the ensemble average of each local channel, Eq.~\eqref{eq:independent-pauli}. It is the
independent stochastic model and also defines each schedule's decoder, which is built at the baseline and frozen
across all parameter points of that schedule.
\end{itemize}

\paragraph*{Local Pauli twirling.} Twirling replaces a coherent error by a mixture of Pauli errors and removes the
interference between its Pauli components~\cite{Knill2004,Wallman2016,GellerZhou2013,Cai2020PauliConjugation}. For
the error unitary $U_\ell$ at a location acting on $n_\ell$ qubits,
\begin{equation}
\mathcal E^{\rm PT}_\ell(\rho\mid\boldsymbol\theta_\ell)=\sum_{P\in\mathcal P_{n_\ell}}q_{\ell,P}\,P\rho P,\qquad
q_{\ell,P}=\Bigl|\frac{\mathrm{Tr}(PU_\ell)}{2^{n_\ell}}\Bigr|^2 ,
\label{eq:local-pauli-twirl}
\end{equation}
with $\mathcal P_n=\{I,X,Y,Z\}^{\otimes n}$. For a single-qubit error $U=\exp[-\frac i2(\theta_XX+\theta_YY+\theta_ZZ)]$
(idling, shuttling, or a Hadamard's field error) and $r=|\boldsymbol\theta|$,
\begin{equation}
q_I=\cos^2(r/2),\qquad q_a=\frac{\theta_a^2}{r^2}\sin^2(r/2),\quad a\in\{X,Y,Z\} ;
\label{eq:single-qubit-twirl}
\end{equation}
shuttling keeps all three Paulis. At a CZ the single-qubit parts of both qubits and the exchange term $\theta_JZZ$ are
exponentiated together and twirled as one two-qubit unitary, which keeps the correlation between them.

\paragraph*{Independent model.} Averaging each local probability over the field,
\begin{equation}
p_{\ell,P}=\mathbb E_{\boldsymbol\theta_\ell}\bigl[q_{\ell,P}(\boldsymbol\theta_\ell)\bigr],\qquad
\mathcal E^{\rm ind}_\ell(\rho)=\sum_Pp_{\ell,P}P\rho P,
\label{eq:independent-pauli}
\end{equation}
keeps the local Pauli probabilities and removes all correlations between locations. For a single generator,
$U=e^{-i\theta P/2}$ with $\theta\sim\mathcal N(0,v)$, $p_P=(1-e^{-v/2})/2$; general one- and two-qubit channels are
averaged numerically over their local covariance blocks (scrambled Sobol points~\cite{Sobol1967,Owen1998}).

\subsection{Why coherent errors can be worse: two rotations}
\label{app:coherent-accumulation}

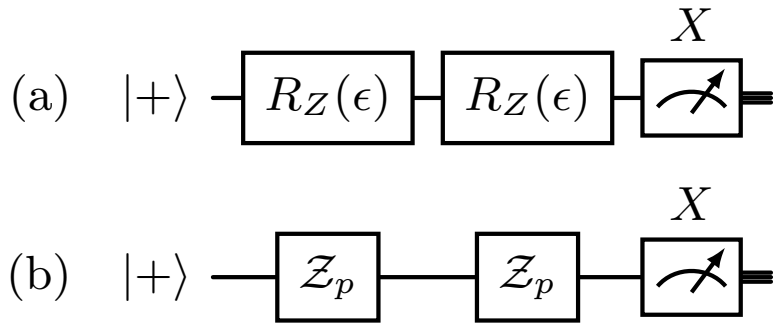
\begin{figure}[t]
    \centering
    \begin{quantikz}[row sep=0.6cm, column sep=0.2cm]
    \lstick{$\text{(a)}\quad\lvert+\rangle$} & \gate{R_Z(\epsilon)} & \gate{R_Z(\epsilon)} & \meter{X} & \cw \\
    \lstick{$\text{(b)}\quad\lvert+\rangle$} & \gate{\mathcal{Z}_p} & \gate{\mathcal{Z}_p} & \meter{X} & \cw
    \end{quantikz}
    \caption{Two identical coherent $Z$ rotations (a) against two independent $Z$ errors of probability
    $p=\sin^2(\epsilon/2)$ (b), each followed by an $X$ measurement. The $-1$ outcome is twice as likely in (a).}
    \label{fig:coherent-vs-twirled}
\end{figure}

A qubit prepared in $|+\rangle$ undergoes two identical rotations $R_Z(\epsilon)=cI-isZ$, with $c=\cos(\epsilon/2)$
and $s=\sin(\epsilon/2)$, and is measured in the $X$ basis [Fig.~\ref{fig:coherent-vs-twirled}(a)]. Since
$R_Z(\epsilon)^2|+\rangle=(c^2-s^2)|+\rangle-2ics|-\rangle$, the failure probability is
$p_{\rm coherent}=4c^2s^2=\sin^2\epsilon$. Twirled, each rotation is a $Z$ error with probability $p=s^2$
[Fig.~\ref{fig:coherent-vs-twirled}(b)], and failure needs exactly one of them:
$p_{\rm twirled}=2p(1-p)=2s^2c^2=\tfrac12p_{\rm coherent}$. The two single-error histories each contribute an amplitude
$-ics$; coherently the amplitudes add before squaring, twirled their probabilities add. Correlated rotations of equal
sign, as a shared field produces within $\xi$ and $\tau_c$, therefore fail more often than their twirled versions,
although coherent errors need not always increase failure~\cite{Debroy2018StabilizerSlicing,rajmohan2026correlated}.

\section{Schedule statistics}
\label{app:statistics}

\paragraph*{Sampling.} For every code we draw 20 orders from its pool and schedule each on a small lab of the layout,
with both readout schemes. Each run has its own frozen decoder and $3\times10^4$ twirled shots. The results describe
the orders the pool search kept, not every certified order.
\begin{table}[htbp!]
\caption{Total dot count $N_{\rm D}$ and QEC cycle time $T_{\rm cyc}$ (in $\mu$s, in parentheses) of the codes of
Table~\ref{tab:small_qldpc} for interleaved readout. $\dagger$ marks a $2\times N$ rail longer than 27 dots is needed.}
\label{tab:interleaved}
\begin{ruledtabular}
\begin{tabular}{@{}lccc@{}}
Code & $2\times N$ & C--D--C & D--C--D \\
\hline
$[[7,1,3]]$ & 19 (5.36) & 21 (5.62) & 18 (5.54) \\
$[[9,1,3]]_{\rm RS}$ & 22 (7.58) & 27 (5.70) & 21 (5.17) \\
$[[10,2,3]]$ & 32 (10.67) & 42 (6.70) & -- \\
$[[12,2,3]]_{\rm BB}$ & 32 (9.50) & 40 (6.27) & -- \\
$[[12,2,3]]_{\rm SAT}$ & 29 (10.68) & 36 (5.66) & 28 (6.14) \\
$[[12,3,3]]$ & 31 (10.36) & 40 (7.16) & 28 (7.67) \\
$[[14,2,3]]$ & 33 (8.86) & 42 (6.11) & -- \\
$[[16,6,3]]$ & 37 (10.20) & 48 (7.24) & 34 (7.21) \\
$[[18,4,3]]$ & 43 (10.31) & -- & -- \\
$[[12,2,4]]$ & 32 (10.45) & 42 (7.03) & 30 (7.61) \\
$[[16,1,4]]_{\rm RS}$ & 36 (8.45) & 48 (11.33) & -- \\
$[[16,2,4]]$ & 42 (9.45) & 52 (9.76) & -- \\
$[[16,4,4]]$ & 40 (12.03) & 52 (8.10) & -- \\
$[[16,6,4]]$ & 38 (11.84) & 48 (7.95) & 34 (7.64) \\
$[[18,4,4]]$ & 52$^\dagger$ (13.63) & -- & -- \\
$[[17,1,5]]_{\rm A}$ & 42 (10.36) & 51 (9.47) & -- \\
$[[17,1,5]]_{\rm B}$ & 42 (10.26) & 51 (9.26) & -- \\
$[[19,1,5]]$ & 47$^\dagger$ (10.95) & -- & -- \\
\end{tabular}
\end{ruledtabular}
\end{table}
\paragraph*{Code against schedule.} For run $r$ of code $c$, order $o$ and readout scheme $s$ we fit
\begin{equation}
\ln\mathrm{LFR}_r=\mu_{c,s}+u_{c,o}+v_{c,o,s}+e_r ,
\label{eq:mixed}
\end{equation}
with a typical value $\mu_{c,s}$ per code and scheme, random effects $u_{c,o}\sim\mathcal N(0,\sigma_o^2)$ of the order
and $v_{c,o,s}\sim\mathcal N(0,\sigma_v^2)$ of the rest of the schedule (placement and readout timing), and shot noise
$e_r$ of known variance (restricted maximum likelihood). Table~\ref{tab:variance} gives the shares on $2\times N$.

\begin{table}[b]
\caption{Variance of $\ln$LFR on the $2\times N$ small lab [Eq.~\eqref{eq:mixed}], 20 certified orders per code, both
readout schemes, $3\times10^4$ twirled shots per run.}
\label{tab:variance}
\begin{ruledtabular}
\begin{tabular}{@{}lcc@{}}
Source & Share & One s.d.\ (factor) \\
\hline
code & 90\% & $\times1.60$ \\
CNOT order & 2\% & \\
rest of the schedule & 2.5\% & \\
schedule (order and rest) & 4.5\% & $\times1.11$ \\
shot noise & 6\% & \\
\end{tabular}
\end{ruledtabular}
\end{table}

\paragraph*{The quantities of Eq.~\eqref{eq:formulaLFR}.} The structural estimate of a detector error model is the
failure probability of an ideal decoder to second order: every syndrome produced by one or two fault mechanisms is
assigned to its most probable logical class, and the probability of every other class counts as
failure~\cite{ManesClaes2025}. With the model's averaged channels it gives $\bar p$, shared over the $k$ logical
qubits and divided by $d$ like the LFR. The field error $\epsilon_{\rm f}$ is the summed averaged error probability of
all locations except SPAM (field segments, decoupling pulses and Hadamard control errors) divided by $d$; it measures
how often three or more faults combine, which $\bar p$ misses. For $d=5$ the second-order estimate misses the leading
three-fault term, so Eq.~\eqref{eq:formulaLFR} is restricted to $d=3,4$.

\paragraph*{Interleaved readout.} With decoupled idle windows, end readout gives on $2\times N$ a typical LFR 0.93
times that of interleaved readout (median over codes, from 0.69 for [[19,1,5]] to 1.02 for Steane), and the shorter
cycle for every code but [[10,2,3]]. On $3\times N$ the two schemes give about the same typical LFR, although their cycle times differ. Table~\ref{tab:interleaved} lists the interleaved dot counts and cycle times.

\section{Details of code construction}
\label{app:code_constructions}

Here we provide details of construction of codes listed in Table~\ref{tab:small_qldpc},
omitting the known codes like \([[7,1,3]]\) Steane code and the standard rotated surface code and toric codes. All matrices are over $\mathbb F_2$, with
$H_XH_Z^{\mathsf T}=0$ and
$k=n-\operatorname{rank}H_X-\operatorname{rank}H_Z$.
The number of measured checks can exceed their rank.
The parameters below define the stabilizer codes; the circuit distances
depend separately on the syndrome-extraction schedules.

\paragraph{Bicycle constructions.}
For commuting $L\times L$ matrices $A$ and $B$, we use
\begin{equation}
H_X=[A\;B],\qquad H_Z=[B^{\mathsf T}\;A^{\mathsf T}],
\qquad n=2L.
\label{eq:appendix_bicycle}
\end{equation}
Let $S_\ell$ be the \(L \times L \) cyclic shift matrix with \(L\) being the lift size and
$(S_\ell)_{ij}=\delta_{j,i+1\;(\mathrm{mod}\,\ell)}$.
The $[[10,2,3]]$ code is a cyclic two-block group-algebra or 2BGA
(generalized bicycle) code~\cite{LinPryadko2023}.
Its lift is $L=5$, with
\begin{equation}
\begin{aligned}
A&=I+S_5^4,\\
B&=I+S_5^2+S_5^3+S_5^4,
\end{aligned}
\end{equation}
corresponding to $a(x)=1+x^4$ and
$b(x)=1+x^2+x^3+x^4$ modulo $x^5-1$.
It has five weight-six checks of each type, each check matrix
having rank four.

For the bivariate bicycle codes \cite{bravyi2024high}, set
$x=S_\ell\otimes I_m$, $y=I_\ell\otimes S_m$ and $L=\ell m$.
The parameters reproducing the selected matrices, up to relabelling, are
\begin{center}
\begin{tabular}{@{}lcccc@{}}
\toprule
Code & $(\ell,m)$ & $A=a(x,y)$ & $B=b(x,y)$ & $w$\\
\midrule
$[[12,2,3]]_{\rm BB}$ & $(2,3)$ & $x+y^2$ & $I+y$ & 4\\
$[[18,4,4]]_{\rm BB}$ & $(3,3)$ & $I+x+xy$ & $I+y+xy$ & 6\\
\bottomrule
\end{tabular}
\end{center}
The twelve-qubit code has six checks of each type and ranks
$(5,5)$. The eighteen-qubit code has nine checks of each type
and ranks $(7,7)$. The latter is the generalized toric-code
construction of Ref.~\cite{Liang2025}, with torus basis vectors
$(0,3)$ and $(3,0)$; this particular member has ordinary
$3\times3$ periodicity. Note that bicycle construction gives redundant checks which we retain while implementing because they improve the decoding performance. 

\paragraph{Boolean satisfiability (SAT)-derived CSS codes.} 

The codes $[[12,2,3]]$, $[[14,2,3]]$, $[[18,4,3]]$,
$[[12,2,4]]$, $[[16,4,4]]$, and $[[16,6,3]]$ were found using
Boolean satisfiability (SAT) searches imposing CSS commutation,
check-weight bounds, and low-weight error-detection constraints.
Their check matrices are adopted from the qLDPC
Challenge~\cite{unitary2026qldpc}, to which we refer for construction
and search details.

\paragraph{Quantum Reed--Muller code.}
The $[[16,6,4]]$ quantum Reed--Muller code is constructed from
the classical $\mathrm{RM}(1,4)$ code. We refer to
Ref.~\cite{steane1996multiple} for construction details.

\paragraph{Color codes.}
All three color codes are self-dual CSS codes so $H_X=H_Z$.
The $[[17,1,5]]_{\rm A}$ code uses a doubling construction
that combines a seven-qubit color code with two five-qubit
blocks based on a classical even-parity code.
The $[[17,1,5]]_{\rm B}$ code is constructed on a finite patch
of the square--octagon ($4.8.8$) lattice, with qubits on
vertices and checks acting on the qubits surrounding each face.
Both entries have eight independent checks of each type:
seven of weight four and one of weight eight.
Labels A and B distinguish the catalogue constructions without
implying inequivalence; their explicit check matrices are
available in Ref.~\cite{unitary2026qldpc}.

The $[[19,1,5]]$ code is the triangular $6.6.6$ color code,
constructed from a triangular patch of the hexagonal lattice.
Each face supports both an $X$- and a $Z$-check, giving nine
independent checks of each type: six weight-four boundary
checks and three weight-six checks.
Further construction details are given in
Ref.~\cite{BombinMartinDelgado2006}.

\end{document}